\documentclass[10pt,a4paper,twocolumn]{article}
\usepackage[margin=18mm,columnsep=7mm]{geometry}
\usepackage[T1]{fontenc}
\usepackage[utf8]{inputenc}
\usepackage{lmodern,amsmath,amssymb,booktabs,array,graphicx,microtype,placeins}
\usepackage[hidelinks]{hyperref}
\graphicspath{{figures/}}
\newcommand{\BHP}{\mathrm{BHP}}
\newcommand{\DPP}{\mathrm{DPP}}
\title{Supervisory Model Predictive Control of Two-Stage Driller's Method Circulation in Deepwater Wells}
\author{\textbf{Athanasios Zeris}\textsuperscript{*}}
\date{}

\begin{document}
\twocolumn[\begin{@twocolumnfalse}\maketitle
\begin{abstract}
Well-control circulation following a gas influx requires pressure regulation while gas is removed and the composition of the circulating fluid changes. Driller's Method divides this operation into two circulations: the first removes the influx using the original drilling mud, and the second introduces heavier kill mud to restore the intended hydrostatic conditions. This study introduces and evaluates a supervisory model predictive control (MPC) formulation for coordinating pump mass flow and choke opening during both circulations in a deepwater well. A one-dimensional multiphase finite-volume model describes fluid transport through the drillstring, annulus and choke line. It simulates the controlled process and provides nominal pressure predictions for the controller. Numerical experiments compare MPC with proportional--integral (PI) control and examine pressure constraints, actuator limitations and the effect of reduced choke effectiveness. MPC improves nominal pressure tracking, but satisfying predicted pressure constraints does not necessarily ensure their satisfaction in the simulated process. Hydraulic prediction time remains a practical limitation. Additional simulations examine how the numerical grid affects the pressure response during mud replacement. Predicting the future standpipe pressure reference provides little improvement under the tested actuator limits. The controller is also extended to limit casing-shoe pressure. Reducing the casing-shoe pressure limit used in the optimization by 5 kPa eliminates the recorded violations of the original assumed limit during the investigated interval of the second circulation, although drillpipe and bottomhole pressure tracking errors increase. These results establish numerical performance, not field validation or a guarantee of well safety.
\end{abstract}\vspace{4mm}\end{@twocolumnfalse}]
\begingroup\renewcommand{\thefootnote}{\fnsymbol{footnote}}\footnotetext[1]{Independent Researcher, Athens, Greece. Email: \mbox{\href{mailto:athzeris@gmail.com}{athzeris@gmail.com}}. ORCID: \href{https://orcid.org/0009-0002-6907-2400}{0009-0002-6907-2400}.}\endgroup
\section*{Nomenclature}
{\small\setlength{\tabcolsep}{3pt}
\noindent\hangindent=1em $D,A,C$: Drillstring, annulus, choke-line domains.\par
\noindent\hangindent=1em $O,K,G$: Original mud, kill mud, gas.\par
\noindent\hangindent=1em $t,\tau,t_{\rm tr}$: Time, integration variable, stage transition (s).\par
\noindent\hangindent=1em $z,L_D,\Delta z$: Axial coordinate, drillstring length, cell length (m).\par
\noindent\hangindent=1em $A,A_e,A_{\max}$: Flow area, effective and maximum restriction areas (m$^2$).\par
\noindent\hangindent=1em $V_{\rm cell},V_i,M_i$: Cell volume, constituent volume (m$^3$), constituent mass (kg).\par
\noindent\hangindent=1em $m_i,\rho_i(p),\rho_{i,0},\rho$: Partial, intrinsic, reference and mixture densities (kg/m$^3$).\par
\noindent\hangindent=1em $Y_i,\alpha_i,f_{D,m},\chi$: Mass fraction, volume fraction, drillstring kill-liquid mass fraction, inlet kill fraction.\par
\noindent\hangindent=1em $v,c,J$: Velocity, acoustic speed (m/s), momentum density (kg/m$^2$/s).\par
\noindent\hangindent=1em $p,p_0,p_{G,0},K_i$: Absolute pressure, reference pressures, liquid bulk modulus (Pa).\par
\noindent\hangindent=1em $g,f_D,D_h,C_d$: Gravity (m/s$^2$), friction factor, hydraulic diameter (m), discharge coefficient.\par
\noindent\hangindent=1em $U,\mathcal F,S,\widehat F$: Local conservative state, physical flux, source, numerical flux.\par
\noindent\hangindent=1em $s_G,q_G,\mathcal P$: Gas source (kg/m$^3$/s), gas influx (kg/s), formation productivity.\par
\noindent\hangindent=1em $b_i,p_L,p_R$: Local pressure gradient (Pa/m), reconstructed pressures (Pa).\par
\noindent\hangindent=1em $H,a,h$: Intermediate flux, signal speed (m/s), total mass flux (kg/m$^2$/s).\par
\noindent\hangindent=1em $r,\ell,N_r$: Domain index, cell index, number of cells in domain $r$.\par
\noindent\hangindent=1em $p_{r,\ell},p_{r,b},p_{r,t}$: Cell-center, extrapolated bottom and top pressures (Pa).\par
\noindent\hangindent=1em $p_f,p_{\rm out},\Delta p$: Local boundary pressure, downstream choke pressure, restriction pressure difference (Pa).\par
\noindent\hangindent=1em $\rho_{\rm nom},\rho^{up},\rho_{\rm in}$: Nominal inlet, upwind and prescribed injected densities (kg/m$^3$).\par
\noindent\hangindent=1em $Y_L,Y_R,Y^{up}$: Left, right and upwind constituent mass-fraction vectors.\par
\noindent\hangindent=1em $F_J$: Axial momentum flux (Pa).\par
\noindent\hangindent=1em $F_\sigma,\mathcal H$: Stage-dependent state derivative and pressure output functions.\par
\noindent\hangindent=1em $q,j$: Restriction mass flow (kg/s), boundary mass flux (kg/m$^2$/s).\par
\noindent\hangindent=1em $Q_K,V_{K,\rm ref}$: Reference volume flow (m$^3$/s), injected reference volume (m$^3$).\par
\noindent\hangindent=1em $p_{\DPP,\rm ref},p_{\DPP,\rm tr},\Delta p_h$: DPP reference, transition DPP, hydrostatic correction (Pa; converted to kPa for MPC).\par
\noindent\hangindent=1em $x,\theta,d,\sigma$: Complete integration state, model parameters, disturbances, circulation stage.\par
\noindent\hangindent=1em $u,\dot m_p,a_c$: Command vector, pump mass flow (kg/s), normalized choke opening.\par
\noindent\hangindent=1em $u^{\rm act},\tau_p,\tau_c$: Actual actuator values, actuator time constants (s).\par
\noindent\hangindent=1em $y,p_{\DPP},p_{\BHP}$: Pressure output vector, drillpipe and bottomhole pressures (Pa; kPa in MPC).\par
\noindent\hangindent=1em $T_s,N_p,N_c,k$: Sample period (s), prediction and control horizon lengths, update index.\par
\noindent\hangindent=1em $\Delta u,\Delta U$: Input increment, vector of future input increments.\par
\noindent\hangindent=1em $u_{\min},u_{\max},\Delta u_{\max}$: Command bounds and maximum increment.\par
\noindent\hangindent=1em $R_k,b_k,\hat Y_k,E_k$: Reference, nominal forecast, predicted pressure and tracking-error vectors (kPa).\par
\noindent\hangindent=1em $G_k,W,V$: Input-response matrix, pressure-error and input-increment weight matrices.\par
\noindent\hangindent=1em $Y_{\min},Y_{\max},\epsilon$: Predicted pressure bounds and relaxation (kPa).\par
\noindent\hangindent=1em $K_P,K_I,e_k,I_k$: PI gains, BHP error (MPa), discrete error sum (MPa).\par
\noindent\hangindent=1em $p_s,p_{s,\max},\delta_s$: Shoe pressure, allowable shoe pressure, pressure margin (kPa in MPC).\par
\noindent\hangindent=1em $b_s,G_s,\hat P_s,\mathbf1$: Nominal shoe forecast, response matrix, predicted shoe pressures, vector of ones.\par
\noindent\hangindent=1em $p_{c,\max},\rho_m,H_s$: Static allowable casing pressure (Pa), mud density (kg/m$^3$), vertical distance (m).\par
\noindent\hangindent=1em $G_f,G_m,G_{\rm req},H_f$: Fracture, mud and required gradients (Pa/m), shoe depth (m).\par
\noindent FV: finite volume; MPC: model predictive control; PI: proportional--integral; QP: quadratic program; BOP: blowout preventer; DPP: drillpipe pressure; BHP: bottomhole pressure; ICP/FCP: initial/final circulating pressure; MAASP: maximum allowable shut-in casing pressure; TVD: true vertical depth; RMSE: root mean square error; EOS: equation of state.\par}

\section{Introduction}
A gas influx during drilling changes the effective density and pressure distribution in the well. After shut-in and stabilization, circulation must transport the influx out while controlling the pressure at the bottom of the well. This is not merely a single pressure-setpoint problem: gas expansion, changing fluid composition, finite actuator authority, and transport delays couple the surface pump and choke to the downhole pressure response. The present study addresses circulation after an influx has already occurred; it does not design an automatic blowout-preventer (BOP) closure system or control ordinary continuous drilling.

Driller's Method separates influx removal and replacement of the original mud by heavier kill mud into two circulations. Conventional operation relies on planned pressure schedules and human or conventional feedback regulation. Mehanna et al.\ \cite{Mehanna2024} compare conventional and reverse circulation, emphasizing annular pressure management when influx volumes challenge kick tolerance. MPC is attractive because it predicts the consequences of future pump/choke moves, handles absolute and rate limits within the optimization, and can explicitly report when simultaneous pressure and actuator requirements cannot be satisfied. These are potential control-design advantages, not a guarantee that a well remains inside its pore/fracture pressure window. General MPC foundations, including step-response prediction, constrained quadratic programming, and constraint softening, are described in standard control texts \cite{Camacho2026,LeeKaisareGarciaMPC}. Multiphase well hydraulics and managed-pressure drilling provide the application context \cite{SunMultiphase}.

Breyholtz et al.\ \cite{Breyholtz2011} proposed multivariable MPC for dual-gradient drilling, coordinating the main mud pump, subsea pump, and drillstring velocity to regulate bottomhole pressure and hook position. Their controller used a low-order predictive model with a higher-fidelity drift-flux simulation plant, imposed input and pressure constraints, and softened controlled-output bounds to avoid optimization infeasibility. They also investigated sensitivity to rheological-model errors and measurement noise. Thus, multivariable drilling MPC, reduced-order prediction against a more detailed plant, and soft pressure constraints are established prior work. Unlike that study, the present work addresses post-influx two-stage Driller's Method circulation, with pump--surface-choke coordination, a mud-displacement-dependent drillpipe-pressure schedule, and an explicit test of infeasibility under reduced choke effectiveness.

Park\'s doctoral research \cite{Park2018} examined nonlinear MPC for managed-pressure drilling using high-fidelity drilling simulators, providing relevant methodological background for predictive control with detailed hydraulic simulation. The thesis reports simplified flow models for MPC and moving-horizon estimation, alongside Hammerstein--Wiener prediction and comparisons of wired drillpipe and mud-pulse feedback. These are simulation results, rather than independent experimental validation of the later journal study. Park et al.\ \cite{ParkPrice2020} developed a real-time high-fidelity flow-model-based MPC and moving-horizon estimation (MHE) framework for managed-pressure drilling. Their simulation study considered normal drilling, pipe connections, and mud-density displacement, and compared configurations with direct downhole-pressure feedback against estimation from available measurements. This establishes relevant prior work on distributed hydraulic prediction, pump/choke coordination, and model-based estimation during density changes. The present study addresses a different operating procedure: post-influx two-circulation Driller's Method, with a stage-dependent drillpipe-pressure reference and an explicit investigation of pressure-constraint infeasibility following reduced choke effectiveness. The two studies should not be interpreted as directly matched performance benchmarks.

Nygaard and N\ae vdal \cite{NygaardNaevdal2006} previously investigated nonlinear MPC for stabilizing annulus bottomhole pressure during underbalanced drilling and pipe connections. Their controller optimized choke opening using a spatially discretized two-phase well model and Levenberg--Marquardt optimization, with pump-flow changes treated as disturbances. The formulation included choke-position and bottomhole-pressure bounds, and its simulations compared predictive control with manual and PI strategies. Thus, distributed multiphase prediction, pressure-constrained drilling MPC, and comparison against PI control are established prior work. Their detailed model also includes annular gas--liquid slip, unlike the homogeneous-mixture approximation adopted here. The present contribution is not the introduction of MPC to drilling, but its application to a supervised two-circulation well-kill sequence with coordinated pump and choke inputs, displacement-dependent drillpipe-pressure references, and explicit diagnosis of pressure-constraint infeasibility under impaired choke authority. These distinct operating conditions preclude a direct numerical performance comparison.

Al Amin et al.\ \cite{AlAminImtiaz2019} experimentally evaluated nonlinear MPC on a pilot-scale managed-pressure-drilling system using a Hammerstein--Wiener pressure predictor and genetic optimization. The pilot-scale tests included normal operation, pump failure and gas influx. Their controller switched from bottomhole-pressure regulation to flow control during a detected influx and returned to pressure regulation after kick mitigation. This establishes prior work on experimentally tested, mode-switching predictive kick control. The present stage supervisor instead implements the two successive circulations of Driller's Method and a displacement-dependent drillpipe-pressure schedule; neither switching control modes nor using NMPC for kick mitigation is claimed as new.

Zhou et al.\ \cite{Zhou2018} developed a real-time transient multiphase model for gas-kick circulation during managed-pressure drilling, including gas--liquid slip, mud-dependent gas dissolution, and variable wellhead backpressure. They compared model pressures with measurements from an experimental well and reported application to shale-gas drilling. Their work establishes the relevance of detailed kick-circulation hydraulics but does not formulate the two-stage, constrained pump--choke MPC problem studied here.

The importance of reliable kick detection and safety-barrier timing is illustrated by Di Maio et al.\ \cite{DiMaio2022}, who used a dynamic event tree to examine escalation from kick to blowout in deepwater drilling with MPD monitoring and safety systems. Their probabilistic/possibilistic risk analysis accounts for uncertain kick characteristics, detection delays, and operator confirmation time. It addresses accident progression and barrier reliability rather than predictive well-kill pressure control; accordingly, it motivates the safety context but does not validate the controller developed here.

The question examined here is therefore specific: \emph{Does a supervisory MPC architecture, using a constrained pump--choke controller, improve pressure tracking over a matched PI controller, and what happens when the desired pressure envelope becomes infeasible under a loss of choke effectiveness?} We answer this through an ordered series of experiments, including negative outcomes, and separately assess the computational burden of the FV forecast. We do not claim field validation, general superiority over all PI tunings, or robust constraint satisfaction.

\section{Driller's Method and the control problem}
\subsection{First circulation: removal of the influx}
At the beginning of the modeled procedure, an influx is present in the annular flow system. In the first circulation, the original-density drilling mud is pumped down the drillstring, through the bit, and upward through the annulus. The returning gas-containing mixture passes through the choke line and the adjustable surface choke to the return system. The principal operational purpose is to remove the influx while managing bottom-hole pressure and the corresponding surface pressure schedule. Gas expansion during ascent changes mixture density and frictional losses; a fixed surface choke position therefore need not maintain a fixed downhole pressure.

In the simulation, the supervisor determines completion from modeled gas-removal criteria. This numerical transition condition has not been independently verified for field use. The pump and choke are the manipulated variables; the BOP is not an MPC input.

\subsection{Second circulation: displacement by kill mud}
After the influx-removal stage, denser kill mud is circulated down the drillstring and subsequently upward through the annulus and choke line. As the denser column progresses, its hydrostatic contribution changes. Accordingly, the desired drillpipe-pressure trajectory is scheduled rather than held at the first-stage value. A pressure controller that ignores the changing fluid distribution may generate large tracking errors even if its immediate pressure feedback is accurate. The supervisor switches the fluid and reference schedule while the MPC continues to allocate pump/choke movements subject to the same physical input bounds.

The conventional pressure sequence is described by Sun \cite[Sec.~5.1.1]{SunMultiphase} and Mehanna et al.\ \cite{Mehanna2024}: the drillpipe pressure is maintained near the initial circulating pressure (ICP) during the first circulation; during the second circulation, it decreases toward the final circulating pressure (FCP) as kill mud fills the drillstring, and is then maintained approximately at FCP while the annulus is displaced. Mehanna et al. also consider reverse circulation, which is \emph{not} simulated here. In the conventional procedure described by Sun, the pump is stopped and the choke closed between circulations, and circulation is subsequently restarted. The present simulation instead switches continuously between stages. It does not reproduce the intermediate shutdown and restart or the final pressure-relief operation. Kill-mud density is prescribed rather than determined from a complete field kill sheet. The study therefore concerns control of the two circulation stages, not automation of the entire operational procedure.

\paragraph{Implemented Stage II reference and limitations.}
In the present implementation, the Stage II reference approximates the hydrostatic pressure change during mud replacement:
\begin{equation}
 \begin{aligned}p_{\mathrm{DPP,ref}}(t)&=p_{\mathrm{DPP,tr}}-\Delta p_h f_{D,m}(t),\\
 \Delta p_h&=(\rho_{K,0}-\rho_{O,0})gL_D.\end{aligned}
 \label{eq:stageIIref}
\end{equation}
where $p_{\mathrm{DPP,tr}}$ is the simulated drillpipe pressure at the Stage I--II transition, $f_{D,m}$ is the kill-mud fraction of the drillstring \emph{liquid mass}, $\rho_{O,0}$ and $\rho_{K,0}$ are the original- and kill-mud reference densities, and $L_D$ is the vertical drillstring length. The fraction $f_{D,m}$ is the total kill-mud mass divided by the combined original- and kill-mud mass in the drillstring, i.e. $\int_D m_K\,dV/\int_D(m_O+m_K)\,dV$. Gas mass is excluded. It ranges from zero before replacement to one after complete liquid replacement. The reference for BHP remains at its simulated transition value. Unlike a schedule based on elapsed pumping time or pumped volume, this reference uses the evolving distributed liquid composition. It does not explicitly calculate the change in circulating friction losses. With $\rho_{O,0}=1200$~kg/m$^3$, $\rho_{K,0}=1250$~kg/m$^3$, $g=9.81$~m/s$^2$, and $L_D=4500$~m, the total prescribed DPP reduction is $2207.25$~kPa (approximately $2.207$~MPa). Because $f_{D,m}$ is a mass fraction rather than a displaced-volume or distributed hydrostatic-head fraction, Eq.~\eqref{eq:stageIIref} is an approximation. For an ideal gas-free two-liquid mixture, the difference in prescribed DPP correction from using the corresponding volume fraction is at most approximately 22.5~kPa with these densities. The starting pressure is taken from the simulated transition, not independently calculated as a field ICP; therefore the endpoint is not guaranteed to coincide with a conventional FCP or a field-derived kill sheet.

At the transition, the prescribed pump-inlet composition switches immediately from original mud to kill mud; the mud already within the three FV domains is \emph{not} replaced instantaneously, but transported by the FV equations. The supervisor uses a simulated residual-gas inventory criterion to initiate this switch, and the MPC uses ideal distributed FV state feedback. Neither constitutes a field-ready transition detector or state estimator. The reference is held constant over each 300~s MPC prediction horizon at the value calculated for the current control update, rather than predicting future changes of the displacement fraction within that horizon.

\paragraph{Casing-pressure evolution.}
The conventional standpipe-pressure schedule is only one part of the well-killing pressure response. During gas removal, expansion and redistribution of the gas change the hydrostatic head in the return path; the casing backpressure required to maintain bottomhole pressure consequently changes. During the second circulation, replacement of original mud by denser kill mud changes the hydrostatic head of the return path again. The present controller tracks DPP and BHP, not a prescribed casing-pressure trajectory. In the deepwater configuration, subsea annular wellhead pressure and surface choke-inlet pressure are distinct because of the intervening return-line hydrostatic head and friction. The DPP and BHP trajectories alone therefore do not constitute a complete comparison with conventional standpipe and casing-pressure schedules; Sec.~\ref{sec:r03} examines the recovered return-path pressures.

\paragraph{Pumping time and displaced volume.}
A conventional ideal displacement estimate for a domain of constant cross-sectional area $A_i$ and length $L_i$ is $t_i=A_iL_i/Q_K$, where $Q_K$ is the constant volumetric kill-mud pumping rate. With a variable pump mass flow $\dot m_p$, the corresponding nominal injected volume, using reference density $\rho_{K,0}$, is
\begin{equation}
 V_{K,\mathrm{ref}}(t)=\int_{t_{\mathrm{tr}}}^{t}\frac{\dot m_p(\tau)}{\rho_{K,0}}\,d\tau.
\end{equation}
This reference-volume calculation neglects compression and interface spreading. It is not the actual volume occupied by kill mud at downhole pressure. The implemented supervisor uses distributed constituent inventories rather than a fixed elapsed-time or injected-volume threshold; the pressure reference in Eq.~\eqref{eq:stageIIref} likewise follows the simulated composition. Thus, pumping time depends on the transient transport of the fluids and the pump flow applied at successive control updates. Minimizing pumping time is not an explicit objective of the present MPC formulation.

\begin{figure*}[t]\centering\includegraphics[width=.78\linewidth]{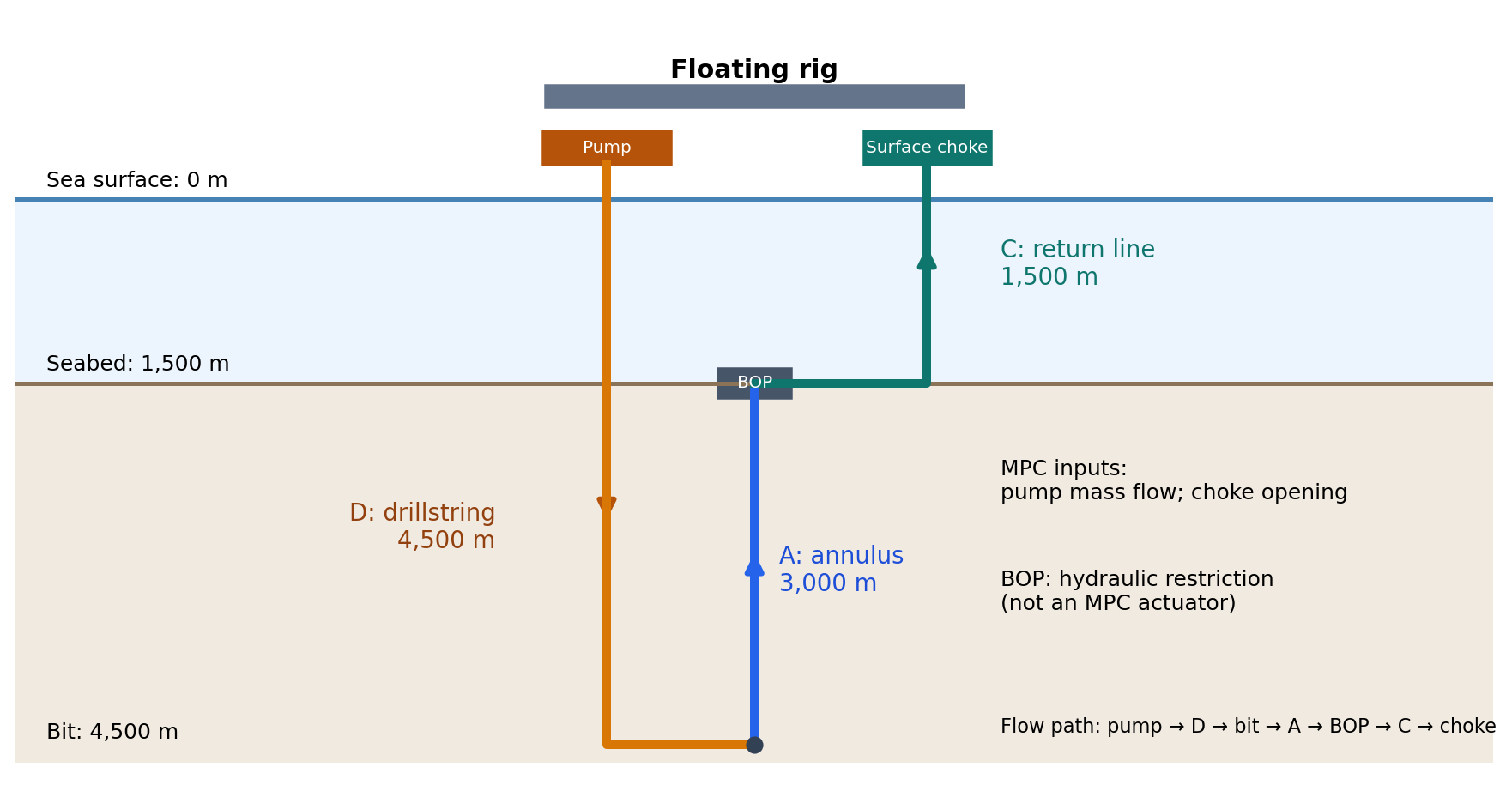}\caption{Vertical geometry of the modeled deepwater well (not to scale): a surface pump drives flow down the 4,500~m drillstring (D), through the bit at 4,500~m below sea surface, and upward through the 3,000~m annulus (A) to the subsea BOP at the 1,500~m seabed. A separate 1,500~m return/choke line (C) carries flow from the BOP to the controlled surface choke on the floating rig. DPP and BHP denote modeled pressure outputs. Surface mud conditioning is outside the three FV domains; the BOP is a fixed hydraulic restriction, not an MPC manipulated input.}\label{fig:well}\end{figure*}

Figure~\ref{fig:well} illustrates the deepwater well geometry and distinguishes the three modeled hydraulic domains from the surface return and mud-conditioning equipment. The surface conditioning loop is shown schematically to illustrate the circulation path and is not included as an additional finite-volume domain.

\subsection{Motivation for constrained MPC in well control}
A PI loop corrects current pressure error, whereas MPC can evaluate a sequence of candidate pump/choke moves against a predicted pressure trajectory \cite{Camacho2026,LeeKaisareGarciaMPC}. Here that distinction matters for three reasons. First, the pressure response is delayed and changes between circulation stages because fluid composition evolves. Second, pump and choke have coupled effects on both DPP and BHP; reducing one error can worsen another. Third, absolute choke limits and finite move rates can make an otherwise desirable pressure trajectory unreachable. MPC makes these trade-offs explicit through the prediction model and constraints. Its advantage must nonetheless be judged by the actual matched comparisons and by whether its forecast can be computed quickly enough.

\section{Three-domain multiphase hydraulic model and numerical implementation}
\subsection{Physical domains, variables and modeling assumptions}
The hydraulic model represents two physically distinct transport processes associated with Driller's Method. During the first circulation, the original drilling mud transports the gas influx out of the well. During the second circulation, a heavier kill mud progressively replaces the original mud to establish the required hydrostatic pressure. Mud replacement changes the spatial distribution of fluid properties; the pressure response depends on gravity, friction and transient fluid motion, rather than hydrostatic pressure alone.

Chin \cite[Chs.~8--9]{MPDStrategy2012} describes transient miscible fluid displacement through coupled momentum and concentration equations, including detailed treatments of annular geometry, non-Newtonian rheology and pipe movement. Chin \cite[Ch.~9]{MPDStrategy2012} also presents a simplified kinematic interface-tracking method for conditions in which mixing regions are small and hydraulic equilibration is rapid. In contrast, the present model evolves cross-sectionally averaged conservative variables along the circulation path, retaining compressibility and axial momentum without explicitly tracking sharp interfaces or resolving the cross-sectional flow field.

The circulation system comprises three coupled one-dimensional domains: the drillstring ($D$), carrying injected mud downward to the bit; the annulus ($A$), returning fluid upward to the subsea BOP; and the choke line ($C$), connecting the subsea return to the controlled surface choke. The pump inlet, bit, inter-domain junctions and choke outlet establish the hydraulic boundary and coupling conditions. Surface mud conditioning and storage are represented through prescribed inlet composition and operating schedules rather than as an additional spatial domain.

The manipulated variables are pump mass flow and normalized surface choke opening; the controlled outputs are drillpipe pressure (DPP) and bottomhole pressure (BHP). The supervisor prescribes the injected mud composition. The subsea BOP is not a manipulated variable of the controller.

Each FV cell contains four conservative variables: the masses of original mud, kill mud and gas per unit mixture volume (kg/m$^3$), and mixture momentum per unit volume (kg/(m$^2$ s)). The nominal discretization comprises 41 drillstring, 31 annular and 21 choke-line cells, giving 93 cells and 372 distributed conservative variables. Additional bookkeeping quantities are included in the simulation implementation.

The model assumes a common velocity for all constituents and an isothermal fluid-property closure. Sun \cite[Secs.~5.2 and 5.3]{SunMultiphase} presents transient well-killing balances for original mud, kill mud and formation-fluid constituents, coupled to momentum and energy equations, with auxiliary phase-velocity and holdup relations described in Chapter~4; Zhou et al.\ \cite{Zhou2018} additionally model slip and gas dissolution during kick circulation. The present formulation uses a simplified Darcy friction closure and does not explicitly resolve gas slip, gas dissolution, detailed thermal transport, critical gas choking, cross-sectional mixing, eccentricity, non-Newtonian rheology or drillpipe movement. It is a control-oriented numerical representation rather than a field-validated hydraulic simulator. Spatial refinement improves the numerical representation of the adopted equations but cannot recover omitted physical mechanisms.

\subsection{Deepwater geometry and hydraulic restrictions}
The modeled well has a water depth of 1,500~m and a total vertical depth of 4,500~m. The drillstring runs from the floating rig to the bit; the annulus extends from the bit to the subsea BOP; and the return line connects the BOP to the surface choke. Their respective lengths are 4,500, 3,000, and 1,500~m, satisfying $L_D=L_A+L_C$. The geometry represents a vertical well; directional-well measured depths are not considered.

\begin{table*}[t]
\centering\small
\caption{Geometry and hydraulic parameters of the three modeled flow domains. Geometric values are rounded for presentation.}
\label{tab:geometry}
\begin{tabular}{@{}lrrr@{}}\toprule
Parameter & Drillstring $D$ & Annulus $A$ & Return line $C$ \\
\midrule
Length $L$ (m) & 4500 & 3000 & 1500 \\
Flow area $A$ ($10^{-3}$ m$^2$) & 9.16 & 24.0 & 4.56 \\
Hydraulic diameter (m) & 0.108 & 0.0890 & 0.0762 \\
Darcy friction factor & 0.02 & 0.02 & 0.02 \\
Gravitational acceleration (m/s$^2$) & 9.81 & 9.81 & 9.81 \\
\bottomrule
\end{tabular}
\end{table*}
Appendix~\ref{app:geometry} gives the numerical flow areas used in the simulations and their geometric interpretation. The bit and subsea BOP are represented by pressure-driven orifice restrictions, each with discharge coefficient $C_d=0.7$ and effective area $5\times10^{-4}$~m$^2$. The surface choke has $C_d=0.7$ and maximum effective area $5\times10^{-4}$~m$^2$; its normalized opening is an MPC input. Pump mass flow is the other manipulated input. These parameters describe a numerical research configuration, not a calibrated field installation. In particular, the presence of a subsea BOP in the flow path does not imply that BOP actuation is optimized.

\subsection{Conservation laws and finite-volume representation}
Sun \cite[Sec.~5.2.1]{SunMultiphase} distinguishes the original and killing liquids in both drillstring and annular conservation equations. Here, the separate constituent balances are retained, but a common axial velocity reduces the momentum description to a single mixture equation. This is a simplified formulation, not a reproduction of the full model in that reference.

\paragraph{Conservative variables and constitutive closure.}
In each constant-area domain, let $z$ increase upward, so that normal drillstring flow has negative velocity. The local state and physical flux are
\begin{equation}
 U=\begin{bmatrix}m_O&m_K&m_G&J\end{bmatrix}^{T},\qquad
 \mathcal{F}(U)=\begin{bmatrix}m_Ov\\m_Kv\\m_Gv\\Jv+p\end{bmatrix},
\end{equation}
where $i$ denotes a fluid constituent. If $M_i$ is its mass within a cell of total volume $V_{\rm cell}$, then $m_i=M_i/V_{\rm cell}$ is its partial mass density. Its intrinsic density $\rho_i(p)=M_i/V_i$ instead uses the volume $V_i$ occupied by that constituent at local absolute pressure $p$. Both densities have units of kg/m$^3$, but their denominators differ. The mixture density is $\rho=\sum_i m_i$, the momentum density is $J=\rho v$, and the mass fraction is $Y_i=m_i/\rho$. All constituents share the axial velocity $v$. The volume fraction is $\alpha_i=m_i/\rho_i(p)=V_i/V_{\rm cell}$. Gas can occupy a substantial volume while contributing little mass. Assuming additive constituent volumes and complete filling, the volume fractions sum to unity. The isothermal pressure closure is
\begin{equation}
 \sum_{i\in\{O,K,G\}}\frac{m_i}{\rho_i(p)}=1,
 \label{eq:volumeclosure}
\end{equation}
with liquid and gas relations
\begin{align}
 \rho_i(p)&=\rho_{i,0}[1+(p-p_0)/K_i],\quad i=O,K,\\
 \rho_G(p)&=\rho_{G,0}p/p_{G,0}.
\end{align}
The liquid relations describe compression through the bulk moduli, whereas the gas density increases proportionally to absolute pressure at constant temperature. Pressure is not transported as a separate conservative variable; it is recovered by 55 bisection iterations within the pressure interval in Table~\ref{tab:fluidprops}. The gas volume fraction is $m_G/\rho_G(p)$. Thus gas expansion and changes in mud composition influence pressure through the volume closure, rather than through an independently prescribed pressure trajectory. The gas law is an idealized isothermal closure, not a calibrated real-gas equation of state.
\begin{table}[t]
\centering\small
\caption{Constitutive parameters from the archived hydraulic configuration used by the completed-run driver.}
\label{tab:fluidprops}
\begin{tabular}{@{}lr@{}}\toprule
Parameter & Value\\\midrule
Original mud reference density & $1200$ kg/m$^3$\\
Kill mud reference density & $1250$ kg/m$^3$\\
Liquid bulk moduli $K_O,K_K$ & $2.0$ GPa\\
Gas reference density & $1.2$ kg/m$^3$\\
Reference pressures $p_0,p_{G,0}$ & $100$ kPa\\
EOS pressure bracket & $0.01$--$100$ MPa\\
Outlet pressure & $100$ kPa\\\bottomrule
\end{tabular}
\end{table}
\paragraph{Mass conservation and axial momentum.}
The axial conservation laws are
\begin{equation}
 \partial_t U+\partial_z\mathcal F(U)=S,\qquad
 S=\begin{bmatrix}0\\0\\s_G\\-\rho g-f_D\rho v|v|/(2D_h)\end{bmatrix}.
\end{equation}
Here $f_D$ is the Darcy friction factor and $D_h$ is hydraulic diameter. Gravity acts downward and friction opposes motion. The general model permits a formation gas source $q_G=\mathcal P\max(p_f-p_{A,1},0)$, distributed uniformly over the volume of the lowest annular cells covering the specified source length. The completed two-stage circulation driver sets productivity $\mathcal P=0$: the gas is already present in the initial state, and no continuing formation influx is imposed.

For a cell of volume $V_i$ the semi-discrete balance is
\begin{equation}
 \frac{d(V_iU_i)}{dt}=A(\widehat F_{i-1/2}-\widehat F_{i+1/2})+V_iS_i.
 \label{eq:fvbalance}
\end{equation}
The nominal cell lengths in D, A and C are respectively $4500/41$, $3000/31$ and $1500/21$ m. The mass leaving one computational cell through a shared boundary enters the adjacent cell. Internal mass transfers therefore do not change the total mass of a constituent within the computational domain. Changes in total constituent mass arise only from fluxes across the external boundaries and from mass source terms.
\paragraph{Calculation of cell-boundary pressures and numerical fluxes.}
To calculate mass and momentum transferred between neighboring cells, the hydraulic conditions at their common boundary must first be estimated. Using cell-center states directly can cause artificial transport even in a stationary hydrostatic column. The implemented scheme reconstructs pressure at each internal face using the local gravity and friction gradient $b_i=-\rho_i^{\rm mix}g-f_D\rho_i^{\rm mix}v_i|v_i|/(2D_h)$, where $\rho_i^{\rm mix}$ denotes cell mixture density. At face $i+1/2$,
\begin{equation}
 p_L=p_i+\tfrac12\Delta z\,b_i,\qquad
 p_R=p_{i+1}-\tfrac12\Delta z\,b_{i+1}.
\end{equation}
Each reconstructed state preserves its originating cell's velocity and mass fractions, with density $\rho^*=[\sum_jY_j/\rho_j(p^*)]^{-1}$. This reconstruction reduces hydrostatic imbalance but is not a proof of exact well balancing.

The acoustic speed describes the propagation of small pressure disturbances. Dividing Eq.~\eqref{eq:volumeclosure} by $\rho$ gives $1/\rho=\sum_j Y_j/\rho_j(p)$. Differentiation at fixed mass fractions gives
\begin{equation}
 \left(\frac{\partial\rho}{\partial p}\right)_Y
 =\rho^2\sum_j\frac{Y_j}{\rho_j^2(p)}\frac{d\rho_j}{dp}.
\end{equation}
Taking the reciprocal yields the isothermal mixture acoustic speed $c^2=(\partial p/\partial\rho)_Y$:
\begin{equation}
 c^2=\left[\rho^2\sum_j\frac{Y_j\rho_j'(p)}{\rho_j(p)^2}\right]^{-1}.
\end{equation}
The numerical flux estimates the transfer rate per unit area across a cell boundary. The intermediate Rusanov flux combines the physical fluxes on both sides with a stabilizing term proportional to the state difference:
\begin{equation}
 H=\tfrac12[\mathcal F(U_L)+\mathcal F(U_R)]
 -\tfrac12 a(U_R-U_L),
\end{equation}
where $a=\max(|v_L|+c_L,|v_R|+c_R)$. The final flux retains the total mass flux $h=\sum_{j=1}^3 H_j$ and momentum flux $H_4$, but replaces the individual constituent fluxes using the composition on the side from which the fluid arrives. This is called upwind selection, denoted by $up$. Here $Y_L$ and $Y_R$ are the mass-fraction vectors on the left and right sides of the boundary. The resulting flux is
\begin{equation}
 \widehat F=\begin{bmatrix}hY_O^{up}\\hY_K^{up}\\hY_G^{up}\\H_4\end{bmatrix},\quad
 Y^{up}=\begin{cases}Y_L,&h\geq0,\\Y_R,&h<0.\end{cases}
\end{equation}
Because the selected mass fractions sum to unity, the three constituent fluxes sum to $h$. This modification avoids applying acoustic dissipation independently to each constituent, which can spread gas or mud composition at an artificial acoustic rate. It preserves the sum of constituent mass fluxes but does not eliminate numerical diffusion or establish positivity for arbitrary states.
\paragraph{Boundary and junction fluxes.}
At the bit, BOP and choke, the signed mass flow is calculated using the quasi-steady restriction law
\begin{equation}
 q=C_d A_e\,\mathrm{sgn}(\Delta p)\sqrt{2\rho_{\rm nom}|\Delta p|}.
\end{equation}
The pressure difference $\Delta p$ is the nominal inlet pressure minus the nominal outlet pressure. Positive flow follows the nominal circulation direction; a negative pressure difference produces reverse flow. The density $\rho_{\rm nom}$ is taken from the nominal inlet cell (drillstring bottom, annulus top or choke-line top), even for reverse flow.

Let $r\in\{D,A,C\}$ identify the domain and $\ell=1,\ldots,N_r$ identify its cells, numbered upward. The pressures at the bottom and top boundaries are estimated by linear extrapolation from the cell centers:
\begin{equation}
\begin{aligned}
p_{r,b}&=1.5p_{r,1}-0.5p_{r,2},\\
p_{r,t}&=1.5p_{r,N_r}-0.5p_{r,N_r-1}.
\end{aligned}
\end{equation}
The pressure differences used in the restriction law are
\begin{equation}
\begin{aligned}
\Delta p_{\rm bit}&=p_{D,b}-p_{A,b},\\
\Delta p_{\rm BOP}&=p_{A,t}-p_{C,b},\\
\Delta p_{\rm choke}&=p_{C,t}-p_{\rm out}.
\end{aligned}
\end{equation}
At the choke $A_e=a_c^{\rm act}A_{\max}$ and $p_{\rm out}$ is prescribed. These simplified restriction relations do not describe critical gas flow.

At each domain boundary, the mass flux $j$ is the signed mass flow rate divided by the domain cross-sectional area, with the sign taken along the upward coordinate. The constituent flux vector is $jY^{up}$. The momentum flux has two contributions: momentum transported by the moving fluid and the pressure force per unit area. Since $j=\rho v$, the convective term $\rho v^2$ becomes $j^2/\rho^{up}$ when the density is selected from the side supplying the fluid. Thus the momentum flux is
\begin{equation}
F_J=\frac{j^2}{\rho^{up}}+p_f.
\end{equation}
Both terms have units of Pa. The local boundary pressure $p_f$ is reconstructed from the gravity and friction gradient in the corresponding domain and is distinct from the extrapolated pressure used in the restriction law. At the bit and BOP the same constituent mass rates leave one domain and enter the other, with signs appropriate to the local coordinate. The momentum coupling is approximate rather than a junction Riemann solution. At the choke, the adjacent internal cell supplies the composition and density for either flow direction; an independent downstream fluid state is not modeled.

At the drillstring top, $j=-\dot m_p^{\rm act}/A_D$. For prescribed injected kill-mud mass fraction $\chi$, the constituent fluxes are $j(1-\chi),j\chi,0$; the momentum flux is $j^2/\rho_{\rm in}+p_f$, with $\rho_{\rm in}=(1-\chi)\rho_{O,0}+\chi\rho_{K,0}$. In the two-stage experiments $\chi$ switches from zero to one. The inlet density interpolation therefore operates at pure-fluid endpoints, not as a general mass-fraction mixture EOS.
\paragraph{State-space representation and outputs.}
Spatial discretization of the constituent mass conservation and axial momentum equations gives four hydraulic variables per cell. The 93 cells therefore contribute 372 variables. Six additional variables record cumulative constituent inlet and outlet masses, two describe actual pump and choke states, and one constant auxiliary variable is retained in the integration state, giving 381 variables in total.

The actual actuator values follow their commands according to first-order dynamics, $\dot u_j^{\rm act}=(u_j-u_j^{\rm act})/\tau_j$, where $j$ here indexes the two actuators. The time constants are $\tau_p=12$ s and $\tau_c=18$ s. The active circulation stage $\sigma\in\{1,2\}$ determines the injected kill-mud fraction: $\chi(1)=0$ and $\chi(2)=1$. The governing conservation equations remain the same, but the inlet composition changes at the transition. Writing $F_\sigma(x,u,d;\theta)=F(x,u,d,\chi(\sigma);\theta)$, where $d$ denotes imposed disturbances and $\theta$ groups model parameters, the system is
\begin{equation}
\begin{aligned}\dot x&=F_\sigma(x,u,d;\theta),\\
u&=[\dot m_p,a_c]^T,\\
y&=\mathcal H(x)=[p_{D,N_D},p_{A,1}]^T.
\end{aligned}
\label{eq:plant}
\end{equation}
The input vector contains the commanded pump mass flow and choke opening. The pressure outputs are the cell-center pressures of the uppermost drillstring cell ($N_D=41$) and the lowest annulus cell ($\ell=1$), respectively. These represent DPP and BHP in the numerical model, rather than reconstructed boundary pressures or physical sensor measurements. The physical output vector is expressed in Pa. For the numerical MPC optimization, pressure outputs, forecasts, references and bounds are expressed in kPa.

The completed-run driver uses relative tolerance $2\times10^{-4}$, absolute tolerance $10^{-6}$ and maximum integration step $0.2$ s, with nonnegative constituent-state constraints and clipping of negative trial constituent values before RHS evaluation. These settings do not constitute a proof of positivity or time-step convergence.

\subsection{The simulation plant, numerical solver and MPC predictor}
Sun \cite[Sec.~5.3.2]{SunMultiphase} describes a four-point finite-difference discretization with spatial and temporal resolution related to gas rise velocity. The present method instead uses conservative finite volumes on a uniform grid within each domain and adaptive time integration. The spatial-sensitivity experiment R01 evaluates the adopted discretization; it does not compare the two numerical methods or establish physical-model accuracy.

The term \emph{plant} normally refers to the physical process being controlled. Since this study contains no physical well experiment, we use \emph{FV simulation plant} to mean the numerical model that generates the controlled response. Its semi-discrete differential equations are integrated in time with a variable-step implicit stiff ODE solver. Thus the FV discretization specifies the spatial model, whereas the ODE solver performs the time integration; the two are not synonymous.

The MPC also uses an FV-based \emph{nominal prediction model}. This model forecasts future pressures from the current simulation state under an assumed future input schedule. Although the plant and predictor share the same underlying hydraulic formulation, they have different roles and can have different inputs or parameters. In particular, the E4 disturbance reduces effective choke opening only in the simulation plant; the predictor continues to use the commanded opening. The ensuing pressure mismatch is therefore genuine within the numerical experiment and is not removed by providing the predictor with the future disturbed plant trajectory.

\paragraph{How the FV model and the MPC work together.}
The FV model calculates how mud and gas move through the well and how the pressures change. It is used in two ways. First, it generates the simulated well response against which the controller is evaluated. Second, the controller runs the same type of hydraulic model forward to estimate what the pressures would be if the current pump and choke commands were maintained. Local response calculations then estimate how changing either command would alter those pressures. The quadratic program (QP) chooses the control changes using this simpler pressure-response relation. It does not solve the full FV mass and momentum equations as constraints within the QP. The FV physics therefore informs the optimization through the nominal forecast and response coefficients, while the full nonlinear FV simulation is used to assess the resulting control action. This distinction reduces the size of the optimization problem, but does not remove the cost of generating the FV forecast or guarantee accurate predictions under all conditions.

At each update, the controller receives the current distributed state directly from the simulation. A real well would require sensors and an estimator to reconstruct the unmeasured fluid distribution, with communication and measurement delays accounted for. The present results do not assume that such a field system has been demonstrated.

\subsection{Verification evidence and its limits}
During model development, numerical checks examined mass conservation, consistency with the equations of state, hydrostatic pressure behavior, and transfer between the hydraulic domains. Checks performed with earlier or differently configured models cannot establish the accuracy of the present configuration. The numerical experiments in Section~5 assess the implemented model and controller separately from those earlier checks.

The model has not been calibrated against a documented field well or a benchmark experimental well-kill data set. Likewise, the illustrative BHP bounds used later are not inferred from pore pressure, fracture pressure or casing-shoe limits. Numerical conservation and solver agreement support internal consistency; they do not establish operational safety.

\section{Supervisory model predictive control}
\subsection{Circulation supervision and feedback}
The controller uses one constrained MPC optimizer and a rule-based supervisor for the two circulation stages. We call this \emph{supervisory MPC} rather than hierarchical MPC: the supervisor selects the operating stage and references, but does not solve another MPC problem. The architecture comprises a circulation supervisor, a nominal FV pressure-prediction model, and a constrained receding-horizon MPC controller. The separate FV simulation plant generates the closed-loop response used for numerical evaluation. The supervisor encodes the operational distinction between removing the influx with original mud (Stage~I) and circulating denser kill mud (Stage~II). It supplies the mud-composition schedule and the corresponding DPP/BHP reference trajectories. A stage transition is determined from modeled circulation and gas-removal criteria; this is not a claim that field personnel could observe every distributed state directly.

At each sampling instant $t_k$, the controller executes the following sequence. First, the current simulated hydraulic state and output information are passed to the controller. Second, the supervisor determines the active circulation stage and pressure-reference schedule. Third, the nominal FV prediction model is initialized from the current state and integrated forward under the assumed future pump/choke schedule; this yields a baseline pressure forecast that already includes the continuing effect of previously applied inputs and evolving fluid composition. Fourth, local input-response information estimates the changes in future DPP and BHP caused by candidate new pump and choke moves. Fifth, the optimizer selects a sequence of input increments that trades pressure tracking against control effort while respecting the stated bounds. Finally, only the first move is sent to the FV simulation plant; the simulated process advances, and the calculation repeats at the next sample.

\begin{figure*}[t]\centering\includegraphics[width=.72\linewidth]{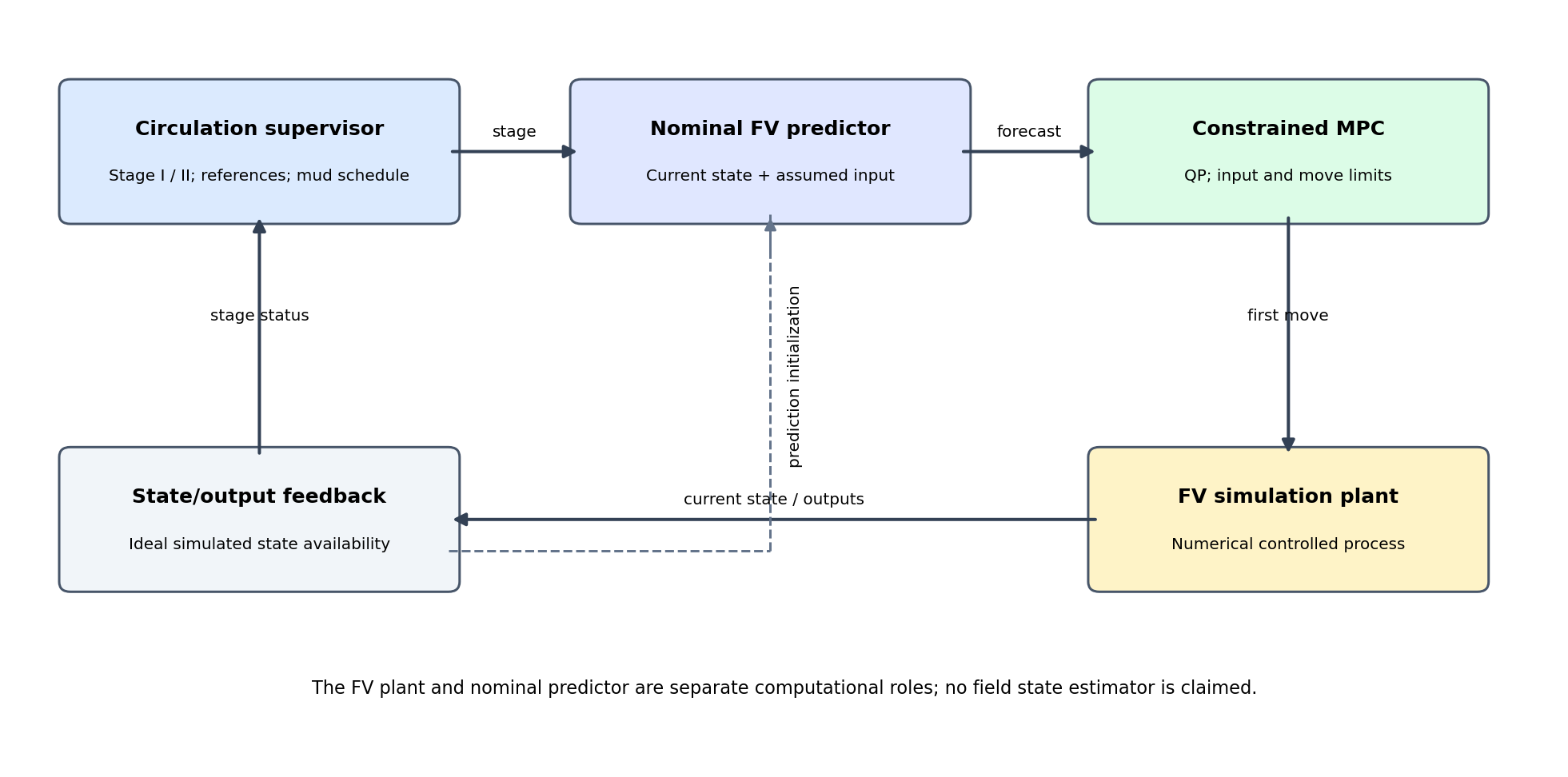}\caption{Supervisory MPC computational flow. The stage supervisor supplies stage-dependent references; the nominal FV predictor and local pump/choke response provide the pressure forecast; the constrained QP computes the first pump/choke move applied to the FV simulation plant. Feedback supplies current state/output information to the predictor and supervisor through a separate path. The diagram describes a simulation controller, not a field-validated state estimator.}\label{fig:architecture}\end{figure*}

The feedback path carries \emph{current} state/output information, not future simulated outputs. The FV simulation plant and FV nominal predictor are separate computational roles, even where they share governing equations. The prediction block supplies future pressure estimates to the optimizer, not to the simulated process. Figure~\ref{fig:architecture} illustrates these dependencies; it is a computational schematic, not a measurement-and-instrumentation specification for a field installation.

\subsection{Controlled variables, references, and disturbances}
Table~\ref{tab:controlvariables} summarizes the signals used in the numerical study. The two pressure outputs are tracked jointly; the pump and surface choke are the only optimized actuators. The BOP is represented as a fixed hydraulic restriction, not a manipulated input. The stage supervisor changes the inlet mud composition and pressure references; it is not a second optimizer.
\begin{table*}[t]\centering\small
\caption{Control signals and imposed changes in the numerical experiments.}\label{tab:controlvariables}
\begin{tabular}{@{}p{.24\linewidth}p{.68\linewidth}@{}}\toprule
Role & Signal and implementation\\\midrule
Controlled outputs & Drillpipe pressure $p_{\mathrm{DPP}}$ and bottom-hole pressure $p_{\mathrm{BHP}}$, evaluated at designated FV cells (kPa).\\
Manipulated inputs & Pump mass flow $\dot m_p$ (kg/s) and normalized surface choke opening $a_c$ (dimensionless); both subject to controller input and move constraints.\\
Stage I setpoints & Stage-I DPP and BHP pressure references prescribed by the circulation setup. These are simulation reference signals, not independently derived field ICP/BHP targets.\\
Stage II setpoints & DPP reference $p_{\mathrm{DPP,tr}}-\Delta p_h f_{D,m}$ from Eq.~\eqref{eq:stageIIref}; BHP reference fixed at its simulated transition value. Both references are held fixed over each MPC prediction horizon at the values evaluated at the current update.\\
Scheduled process change & At the Stage I--II transition, pump-inlet fluid composition changes from original mud to denser kill mud; its transport through the well is simulated dynamically. This is a prescribed operating change, not an unmeasured external disturbance.\\
Imposed E4 disturbance & Effective choke opening in the FV simulation plant is $0.8a_{\mathrm{act}}$ for 300~s after the Stage II transition; the nominal MPC predictor continues to use $a_{\mathrm{act}}$ (Eq.~\eqref{eq:chokedist}).\\
Evolving process conditions & Gas inventory and spatial mud composition evolve within the FV state and affect pressures; these are modeled dynamics rather than separately identified stochastic disturbance inputs.\\
\bottomrule\end{tabular}\end{table*}
The numerical experiments do not prescribe a general disturbance vector with a probability distribution or a field-measured disturbance estimator. In particular, the nominal MPC--PI tracking comparison should not be interpreted as a systematic robustness study across disturbance magnitudes. The Stage~I numerical pressure targets are described by their implemented reference schedule; the present manuscript does not establish independently measured field setpoints.

\subsection{Incremental prediction and quadratic program}
With $T_s=30$ s, $N_p=10$ (300 s), and $N_c=3$ (90 s), the vector of predicted pressures over the prediction horizon is written
\begin{equation}\begin{aligned}\hat Y_k&=b_k+G_k\Delta U_k,\\\Delta U_k&=[\Delta u_{k|k}^{T},\ldots,\Delta u_{k+N_c-1|k}^{T}]^{T}.\end{aligned}\label{eq:pred}\end{equation}
The index $k$ denotes the current control update and $k+j|k$ denotes a quantity planned or predicted $j$ steps ahead using information at update $k$. The physical command increment is $\Delta u_k=u_k-u_{k-1}$. The decision vector $\Delta U_k\in\mathbb R^{6}$ contains the pump and choke increments in time order; it is distinct from the local hydraulic state $U$. The vectors $\hat Y_k,b_k,R_k\in\mathbb R^{20}$ contain DPP and BHP in alternating order at each of the ten future sampling instants, in kPa. The response matrix $G_k\in\mathbb R^{20\times6}$ maps the increments to pressure changes. Its pump columns have units kPa/(kg/s), and its choke columns have units kPa per unit normalized opening. Here $b_k$ is the absolute-pressure forecast with no \emph{new} future input moves, initialized at the current simulation state; $G_k$ contains the step responses to new moves. The no-new-move forecast must include effects of previously applied inputs so that Eq.~\eqref{eq:pred} does not double-count them. The optimization minimizes
\begin{equation}\begin{aligned}\min_{\Delta U_k}\ &E_k^T W E_k+\Delta U_k^T V\Delta U_k,\\ E_k&=b_k+G_k\Delta U_k-R_k.\end{aligned}\label{eq:qp}\end{equation}
subject to
\begin{align}u_{\min}&\le u_{k-1}+\sum_{j=0}^{i}\Delta u_{k+j|k}\le u_{\max},\\
-\Delta u_{\max}&\le\Delta u_{k+j|k}\le\Delta u_{\max},\quad j=0,\ldots,N_c-1.\end{align}
The inequalities apply componentwise to commanded inputs, not to the actual actuator states. $E_k$ is the pressure tracking-error vector, distinct from the scalar PI error. The position bounds apply for $i=0,\ldots,N_c-1$. $W\in\mathbb R^{20\times20}$ and $V\in\mathbb R^{6\times6}$ are block diagonal matrices formed by repeating $\mathrm{diag}(1,20)$ and $\mathrm{diag}(1,100)$, respectively. Their numerical values refer to the stated pressure and input units; they are not invariant under unit conversion. The prediction and control horizons differ: beyond the last optimized move, the commanded input is held at its terminal planned value. The local pump--choke response coefficients are identified for the initial operating stage and reidentified when the supervisor switches to Stage~II; they are not recomputed at every 30~s control update. Thus, the nominal FV forecast is refreshed at each update, while the response approximation is reused between these identification events. This is a practical approximation whose accuracy must be assessed against the simulated FV response.

The step-response identification uses three FV rollouts from the same state: a constant-command baseline and one perturbation per actuator. The nominal perturbation magnitudes are 0.05 kg/s for the pump and 0.002 for the choke; a negative perturbation is used if a positive one would exceed the upper bound. Each pressure difference is divided by the signed perturbation.

The resulting convex quadratic program is solved numerically at each control update. The reported nominal tracking experiments use actuator constraints; the hard BHP envelope is introduced separately as an illustrative numerical test rather than a documented formation pressure window.

\subsection{Controller parameters and reference initialization}
Table~\ref{tab:r02config} records the configuration reproduced in the Stage~II reference-preview experiment. The choke opening is restricted to an interval of $\pm 0.08$ around its initialized operating value of approximately 0.499321, giving lower and upper bounds of 0.419321 and 0.579321, respectively. These bounds define the operating range considered in the numerical experiments. The initial pressure references and residual gas threshold in the table are also rounded for presentation; the underlying values are unchanged (Stage I: 13.571335/63.529310 MPa; Stage II: 13.651117/63.524708 MPa; residual gas threshold: 0.510994 kg). The pressure weights prioritize BHP regulation, while the move weights penalize changes in the two actuators. The pressure and actuator units are those used in the optimization (kPa, kg/s and normalized opening); the numerical weights are not dimensionless physical priorities independent of scaling.
\begin{table}[ht]\centering\small
\caption{Nominal controller configuration verified in the Stage II replay.}\label{tab:r02config}
\begin{tabular}{@{}lr@{}}\toprule
Parameter & Value\\\midrule
$T_s,N_p,N_c$ & 30 s, 10, 3\\
Pump bounds (kg/s) & 19.90--20.10\\
Choke bounds (rounded) & 0.4193--0.5793\\
Pump move limit (kg/s) & 0.030\\
Choke move limit & 0.004\\
Pressure weights (DPP, BHP) & 1, 20\\
Move weights (pump, choke) & 1, 100\\
Stage I DPP/BHP (MPa) & 13.571/63.529\\
Stage II initial DPP/BHP (MPa) & 13.651/63.525\\
Residual gas threshold (kg) & 0.511\\
Confirmation samples & 2\\
Completion fraction per domain & 0.99\\\bottomrule
\end{tabular}\end{table}

\subsection{Hard pressure constraints and soft recovery}
For the constrained feasibility study, predicted BHP is required to remain within an illustrative 63--64 MPa interval. In vector form, $Y_{\min}\le b_k+G_k\Delta U_k\le Y_{\max}$, with the BHP entries bounded by 63000 and 64000 kPa and no additional DPP restriction in this illustrative formulation. The interval is deliberately chosen for a numerical constraint test and is not a geological safety limit. If this QP is infeasible, changing solver tolerances does not create missing actuator authority. In the recovery experiment, a two-stage optimization procedure first minimizes a nonnegative uniform BHP-bound relaxation $\epsilon$, while retaining hard pump/choke position and rate constraints, and then minimizes the tracking objective with relaxation no more than $10^{-3}$~kPa above that minimum. The resulting slack quantifies predicted infeasibility; it does not ensure that the nonlinear FV plant will respect the original bound under model mismatch.

\paragraph{Casing and casing-shoe pressure limits.}
Maximum allowable shut-in casing pressure (MAASP) is distinct from a bottomhole pressure bound. For a static liquid column of uniform density $\rho_m$ between a specified casing-pressure datum and a casing shoe at vertical distance $H_s$ below it, a simplified pressure balance gives
\begin{equation}
 p_{c,\max}=p_{s,\max}-\rho_m g H_s,
\end{equation}
where $p_{s,\max}$ is the allowable pressure at the shoe and all pressures use a consistent datum and reference. This is a general static illustration, not a field-derived limit for the modeled well. During circulation, the evolving mixture density, friction and transient momentum contributions must be accounted for; a static MAASP cannot simply be imposed on the surface choke-inlet pressure in a deepwater return system. The R03 extension in Sec.~\ref{sec:r03} constrains predicted shoe pressure directly, $\hat p_s(k+j\mid k)\leq p_{s,\max}-\delta_s$, using a synthetic shoe location and limit. The earlier BHP experiments do not impose this additional constraint. No field MAASP compliance or casing-shoe integrity is established.

\section{Experimental sequence: questions, tests and decisions}
The experiments were designed sequentially to examine specific questions concerning pressure regulation, actuator constraints and computational performance. All results are deterministic numerical experiments; no population statistics or field-data validation are claimed.
\begin{table*}[t]\centering\small\caption{Research logic of the completed numerical sequence.}\label{tab:sequence}
\begin{tabular}{@{}p{.12\linewidth}p{.40\linewidth}p{.38\linewidth}@{}}\toprule
Test & Question & Outcome and next decision\\
\midrule
E1--E2 & Does MPC improve nominal two-stage tracking against a matched PI controller? & Yes in the tested setup; examine constraints explicitly.\\
E3-A & Do illustrative hard BHP limits alter nominal operation? & No; limits remain inactive, motivating a disturbed test.\\
E4 & What happens when effective choke authority is reduced? & Hard QP becomes infeasible; diagnose the source.\\
E4 diagnostic & Which restrictions drive the local failure? & Move limits dominate the local nominal linear feasibility test.\\
E4-B, E6 & Can soft MPC recover optimization feasibility, and how does its plant response compare with PI? & QP feasibility restored, but both controllers exceed the illustrative BHP limit.\\
E7 & Is the FV predictor computationally practical at $T_s=30$ s? & Fast QP, costly FV forecasts; targeted solver-step acceleration helps, but no worst-case guarantee.\\
\bottomrule\end{tabular}\end{table*}

\subsection{E1--E2: nominal MPC and matched PI circulation}
The nominal PI baseline uses a scheduled pump target of 20.10 kg/s and a BHP feedback loop for the choke. With error in MPa defined as measured minus reference BHP, the choke target is its initial opening plus proportional and integral corrections, with gains 0.024 and 0.0012, respectively. The integral is a discrete sum $I_k=I_{k-1}+e_k$ of the BHP errors $e_k$ in MPa, without multiplication by the sampling interval. The gains $K_P=0.024$ and $K_I=0.0012$ thus refer to this discrete implementation. They were selected through limited preliminary calibration, not comprehensive optimization; the exact historical tuning sequence is not documented here. Conditional integration prevents accumulation when the position or rate limit blocks correction in the required direction. Both commands obey the same position and move limits as MPC. Thus the comparison is between a coordinated two-input MPC and a conventional scheduled-pump, PI-choke strategy, not two equally structured multivariable controllers.

The initial hydraulic state is taken from the preceding numerical kick and initialization procedure, rather than from an imposed pressure offset. Sun \cite[Sec.~5.3.1]{SunMultiphase} similarly describes initialization of well-killing calculations from distributed post-influx hydraulic conditions. The recorded initial state contains the constituent distribution and momentum, with pressure recovered from the constitutive closure. Continuing formation influx is disabled during the completed circulation. This is a numerical scenario, not a reconstruction of a measured field event.

The nominal experiment begins with the same circulation setup and follows Stage I until the stage-transition condition is met; Stage II then introduces kill mud and its corresponding reference schedule. MPC completes at $t=16290$ s with transition at 6510 s; the matched PI experiment completes at 16200 s with transition at 6450 s. The Stage II transition also produces a substantial transient DPP tracking error. In the saved E1 trajectory, the transition occurs at 6510~s; the measured DPP at transition is approximately 13.651~MPa, giving a terminal reference of approximately 11.444~MPa after complete drillstring displacement. At 6600~s, the DPP tracking error is approximately $-1.688$~MPa. This transient is much larger than the mass-versus-volume-fraction approximation and should not be attributed to that approximation alone. Its physical fidelity has not been established: the FV model uses idealized homogeneous multiphase flow, provisional junction/choke closures, and an instantaneous pump-inlet composition change. These observations motivate caution in interpreting pressure transients as field predictions. The initial gas inventory is 51.0994 kg. Tracking RMSE in the nominal comparison excludes the initial sample and uses the reference recorded for each completed control interval. The tracking results are given in Table~\ref{tab:nominal}. DPP error decreases by 35.76\% and BHP error by 74.69\% for MPC relative to this PI baseline. These differences support better tracking in the specified comparison; they do not demonstrate universally superior control or faster completion.
\begin{table*}[t]\centering\caption{Nominal two-stage results for the tested matched MPC and PI controllers.}\label{tab:nominal}\begin{tabular}{@{}lrr@{}}\toprule
Metric & MPC & PI\\
\midrule
DPP tracking RMSE (kPa) & 341.279 & 531.239\\
BHP tracking RMSE (kPa) & 76.049 & 300.430\\
Stage transition (s) & 6510 & 6450\\
Completion (s) & 16290 & 16200\\
\bottomrule\end{tabular}\end{table*}
\begin{figure*}[t]\centering\includegraphics[width=.78\linewidth]{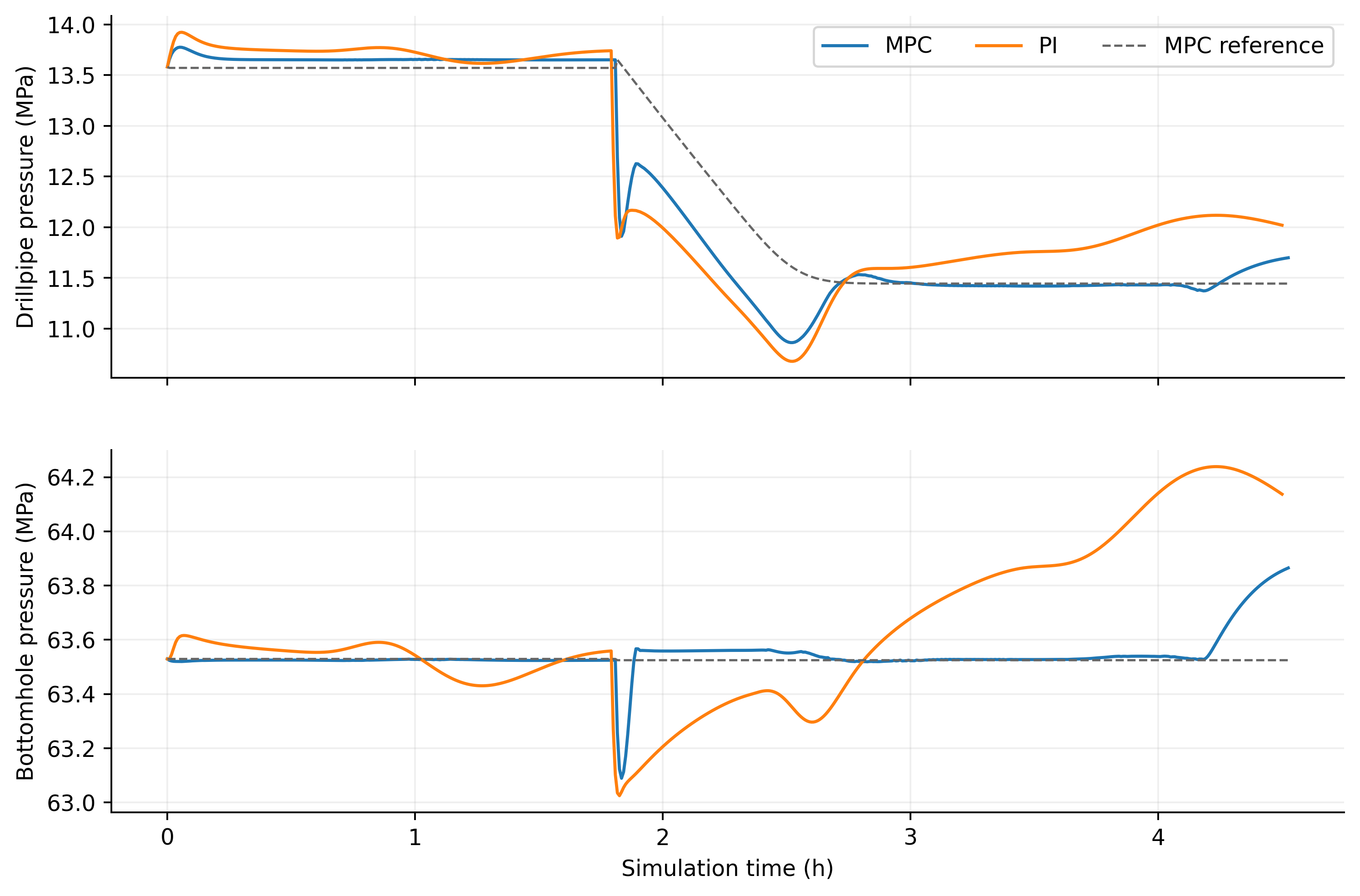}\caption{Nominal two-stage DPP and BHP tracking for the matched MPC and PI simulations; stage changes are determined separately for each controller.}\end{figure*}
\begin{figure*}[t]\centering\includegraphics[width=.78\linewidth]{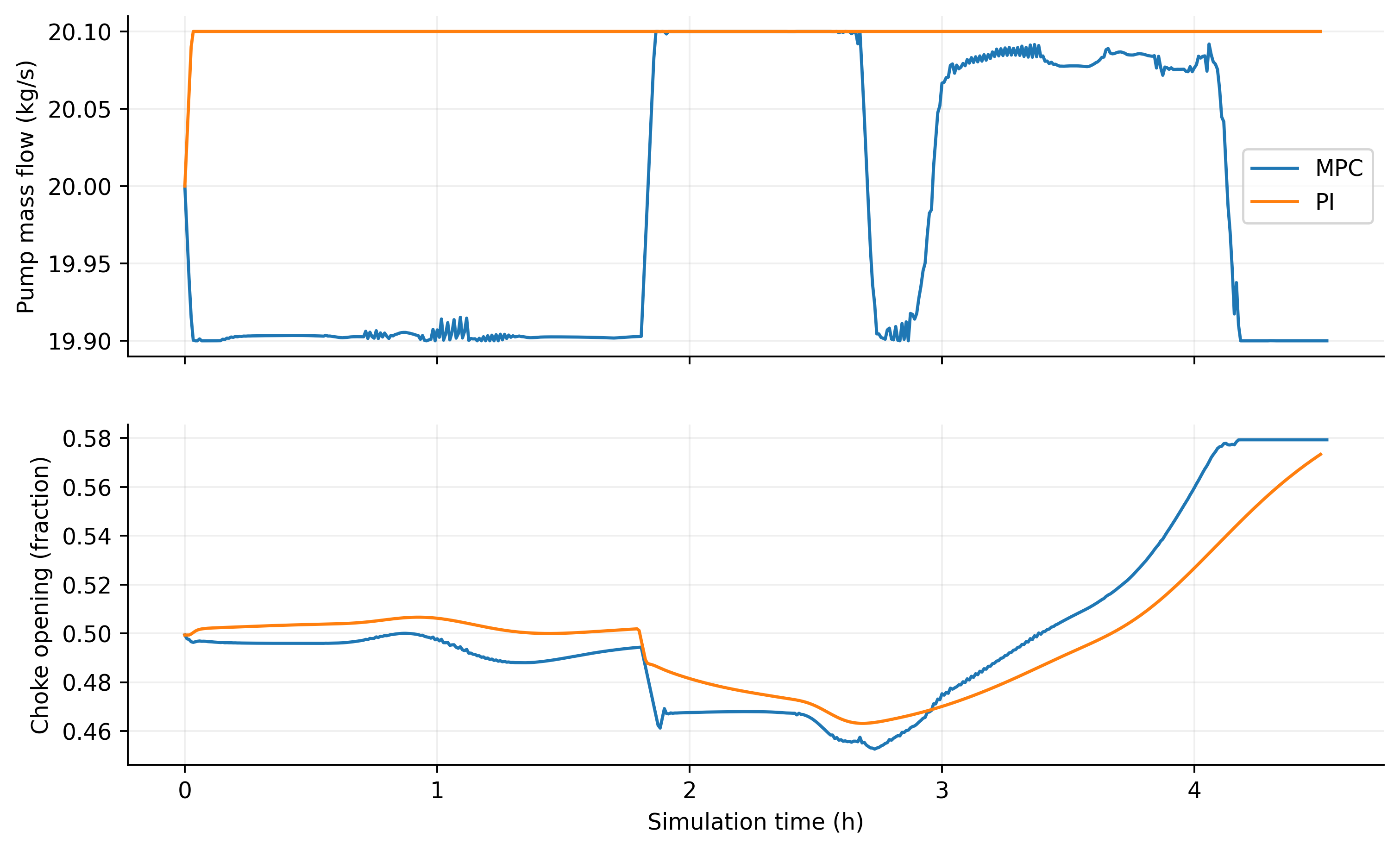}\caption{Pump and choke commands during the two-stage nominal simulations. Their finite authority motivates the subsequent feasibility tests.}\end{figure*}
\begin{figure*}[t]\centering\includegraphics[width=.78\linewidth]{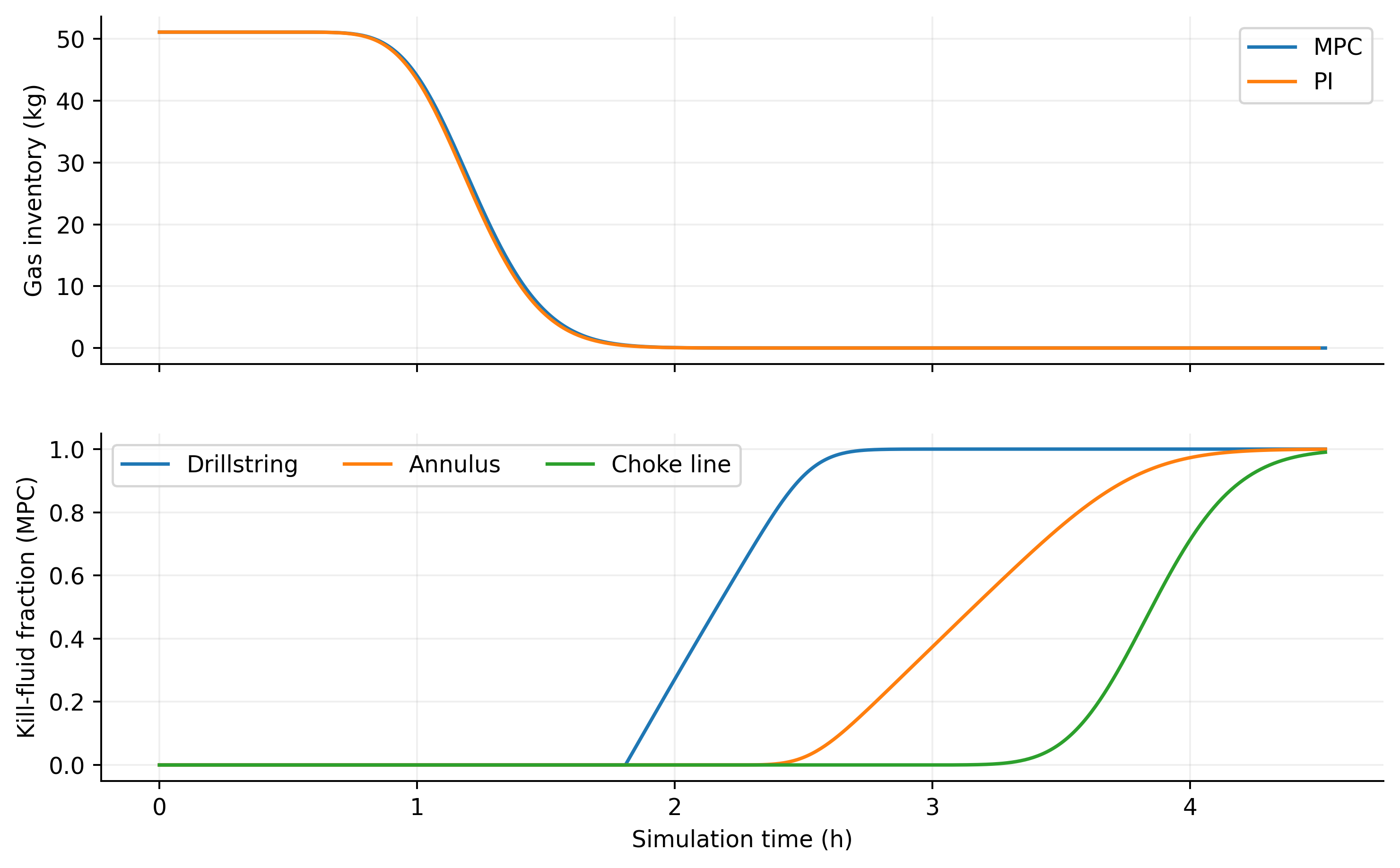}\caption{Simulated gas-inventory reduction and kill-mud transport during the two circulation stages; these are modeled fluid inventories, not field measurements.}\end{figure*}

\subsection{E3-A: nominal hard-bound experiment}
A hard illustrative BHP interval of 63--64 MPa is added to the MPC prediction constraints. No pressure-limit violations or QP failures occur during the nominal simulation, and the pressure constraints remain inactive throughout the run. This is an important negative result: adding a constraint to an optimizer does not establish that the controller can enforce it under disturbances. The next experiment deliberately reduces the available choke authority.

\subsection{E4: Effect of reduced choke effectiveness on pressure regulation}
To examine the controller's response to a difference between the simulated hydraulic process and its prediction model, a temporary reduction of 20\% in effective choke opening is introduced at the beginning of Stage II. This illustrative disturbance is maintained for 300 s, equal to the MPC prediction horizon. The controller retains its nominal prediction model without knowledge of the reduction. The effective choke opening is
\begin{equation}
 a_{\mathrm{eff}}(t)=\begin{cases}0.8\,a_{\mathrm{act}}(t),&6510\le t<6810\ \mathrm{s},\\a_{\mathrm{act}}(t),&\text{otherwise},\end{cases}
 \label{eq:chokedist}
\end{equation}
where $a_{\mathrm{act}}$ is the actual actuator opening and $a_{\mathrm{eff}}$ is the effective opening used to calculate choke flow. The reduction begins at the stage transition, at $t=6510$ s, and ends at 6810 s. Its magnitude is not derived from measurements of a particular choke malfunction. The reduction restricts outflow from the well, increasing pressure. BHP reaches 64.151 MPa at $t=6540$ s and 64.634 MPa at $t=6570$ s. At the latter state, the quadratic optimization problem has no solution satisfying all imposed constraints. Within the nominal pressure prediction model and prescribed actuator limits, no sequence of pump and choke adjustments can satisfy the specified pressure limits.

An additional analysis of the local linear pressure prediction model is performed at this state. With all actuator constraints retained, the predicted BHP constraints require a minimum uniform relaxation of 44.437 kPa. Removing the limits on actuator movement per control update reduces the required relaxation to zero. Removing only the actuator position limits does not eliminate the required relaxation. These results identify the limits on actuator movement as the principal factor preventing simultaneous satisfaction of the imposed constraints in this local analysis. They do not imply that removing such limits would be operationally acceptable. The pressure interval and imposed disturbance are illustrative numerical conditions, not field-established safety limits or measured failure characteristics.

\subsection{E4-B and E6: Pressure constraint relaxation and subsequent pressure recovery}
\begin{figure*}[t]\centering\includegraphics[width=.78\linewidth]{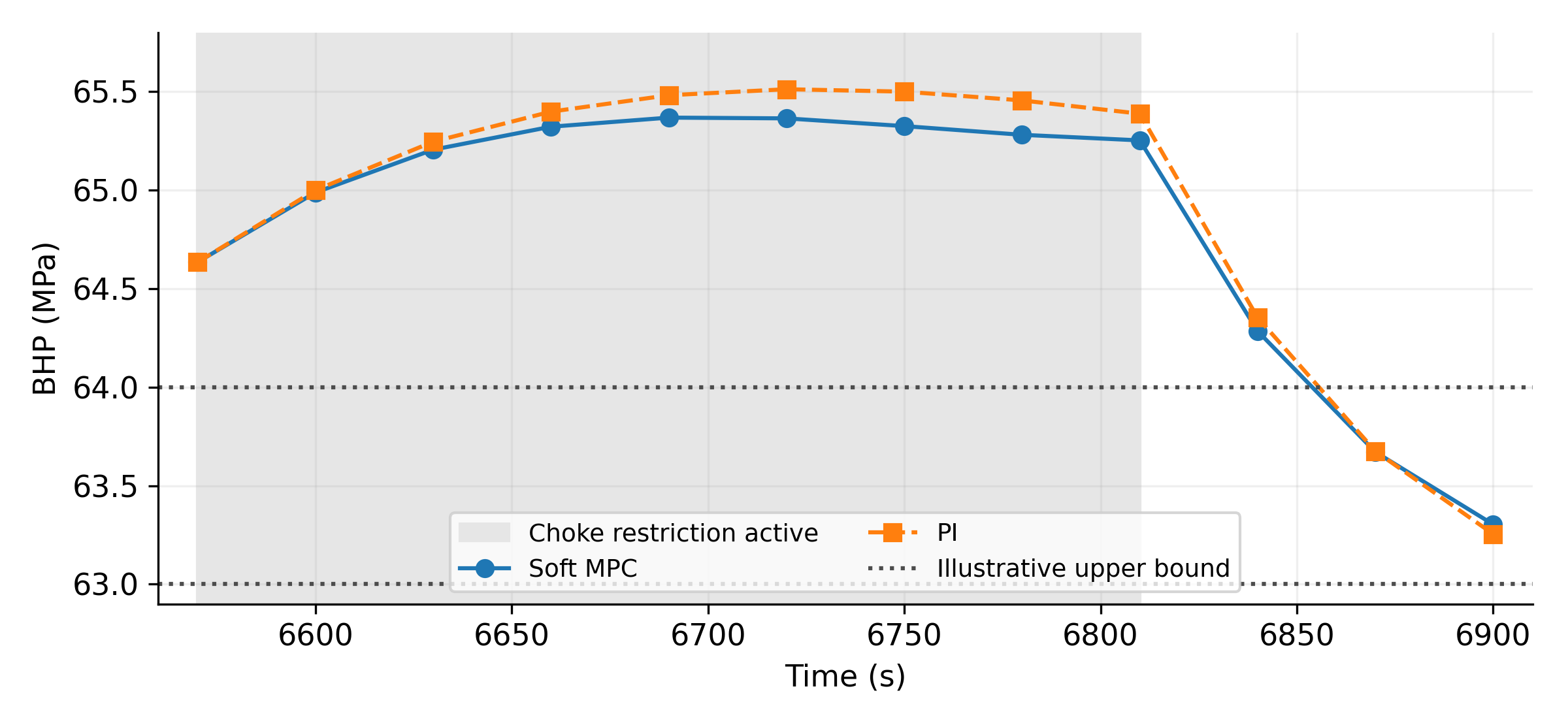}\caption{Complete archived BHP samples for E4-B soft MPC and E6 PI recovery. Lines connect control-update samples; shaded region indicates the imposed choke restriction. The 63--64 MPa interval is illustrative.}\label{fig:recovery}\end{figure*}

Both controllers are initialized from the same hydraulic state at $t=6570$ s, when BHP is 64.634 MPa and therefore already exceeds the prescribed upper limit of 64 MPa. The two-stage pressure-relaxation MPC continuation runs through 6900 s. All 11 subsequent optimizations solve successfully. Figure~\ref{fig:recovery} shows all 12 archived control-update pressure samples for both controllers. The choke restriction remains active until 6810 s. This experiment evaluates recovery after an existing violation, not prevention of the initial excursion.

The maximum BHP at control-update times is 65.367 MPa for soft MPC and 65.511 MPa for PI. The corresponding maxima on the archived within-interval evaluation grids are 65.371 and 65.513 MPa, respectively. The maximum recorded bound exceedances are 1371.069 and 1512.742 kPa, a reduction of 9.37\% for soft MPC. Both methods violate the illustrative interval in ten of eleven recovery intervals. Both return inside the interval at the 6870 s control update, with final BHP values of 63.304 and 63.255 MPa, respectively. These maxima are sampled numerical quantities, not certified continuous-time extrema.

\begin{figure*}[t]\centering\includegraphics[width=.78\linewidth]{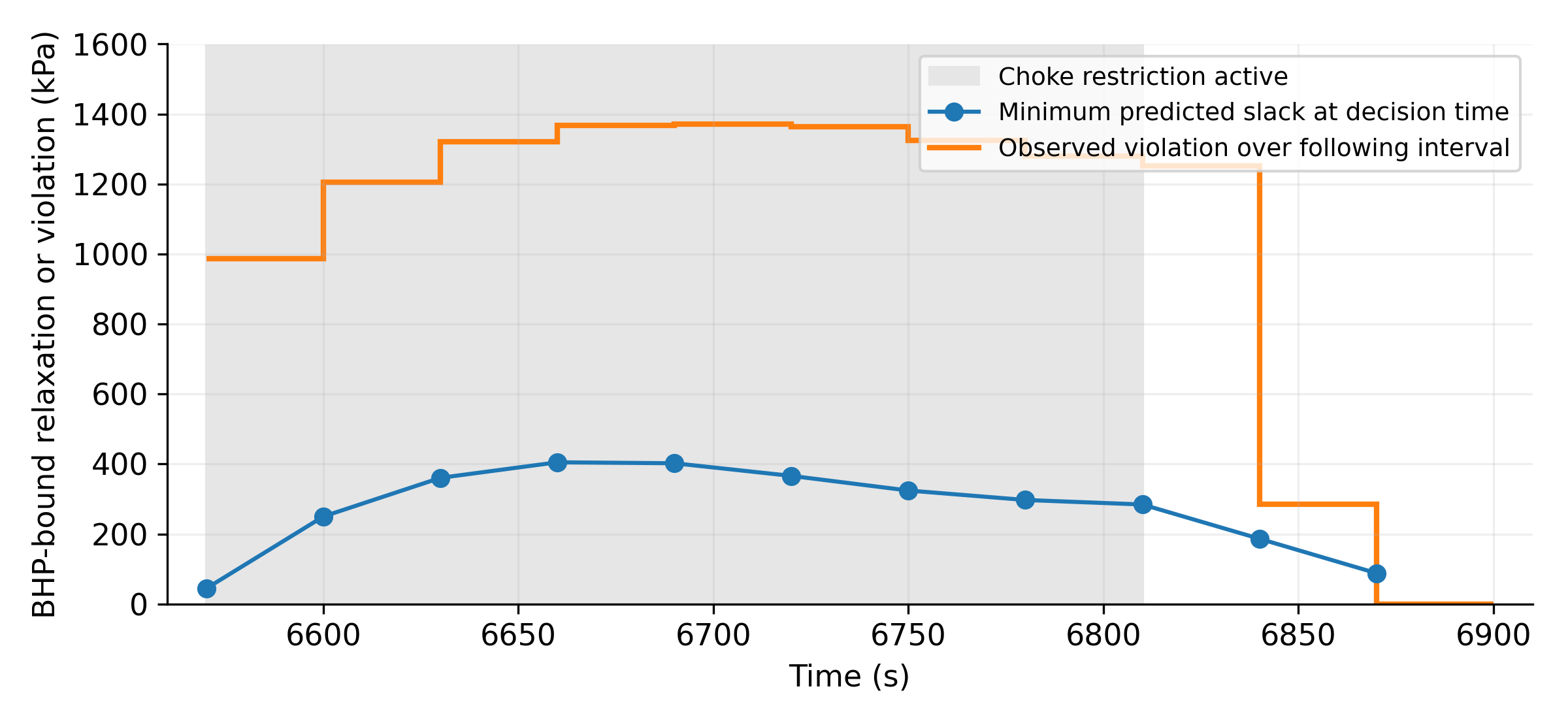}\caption{E4-B: Minimum uniform predicted BHP relaxation at decision times (markers) and maximum recorded BHP-bound violation over each subsequent 30 s plant interval (steps). The shaded region indicates the imposed choke restriction. Predicted slack is not an upper bound on realized violation.}\label{fig:slack}\end{figure*}

Figure~\ref{fig:slack} distinguishes the minimum uniform predicted slack computed at decision time $t_k$ from the maximum recorded bound violation over the following plant integration interval $[t_k,t_{k+1}]$. The former concerns the nominal 300 s prediction horizon; the latter is evaluated at seven equally spaced times in the 30 s plant interval. The first relaxation is 44.437 kPa at 6570 s, and the largest required relaxation is 404.845 kPa at 6660 s. The observed violation is substantially larger during the restriction because the nominal predictor does not include the imposed reduction in choke effectiveness. After the restriction is removed, the pressure returns inside the interval at the control-update times, while a positive predicted slack remains possible because the optimization considers future pressure bounds over its full horizon. The two quantities are not a prediction-error pair and need not coincide. Obtaining a solution to the relaxed optimization problem does not ensure that the physical pressure satisfies the original bounds.

\subsection{E7: prediction time, numerical acceleration and real-time limitations}
The MPC QP itself is inexpensive compared with the 300 s FV forecast. In the full nominal E1 run, the FV forecast averages 20.05 s but reaches 54.89 s, with ten forecast calls exceeding the 30 s control interval. A separate full E3-A run has two such overruns. Consequently, a claim of guaranteed real-time execution is unsupported. The targeted E7-RT-D study instead compares the original FV integrator maximum step of 0.2 s against 0.4 s with the same relative and absolute tolerances at five saved states, repeated twice. The candidate completes all ten forecasts in 11.36--17.73 s, with eight below a preferred 15 s engineering target and a maximum BHP forecast difference of 0.066 kPa. Individual measured speedups range from 1.33 to 1.91. These measurements establish useful numerical acceleration at those states, not worst-case timing or complete controller schedulability; state estimation, QP, initialization and scheduling overhead were excluded.
\begin{figure*}[t]\centering\includegraphics[width=.78\linewidth]{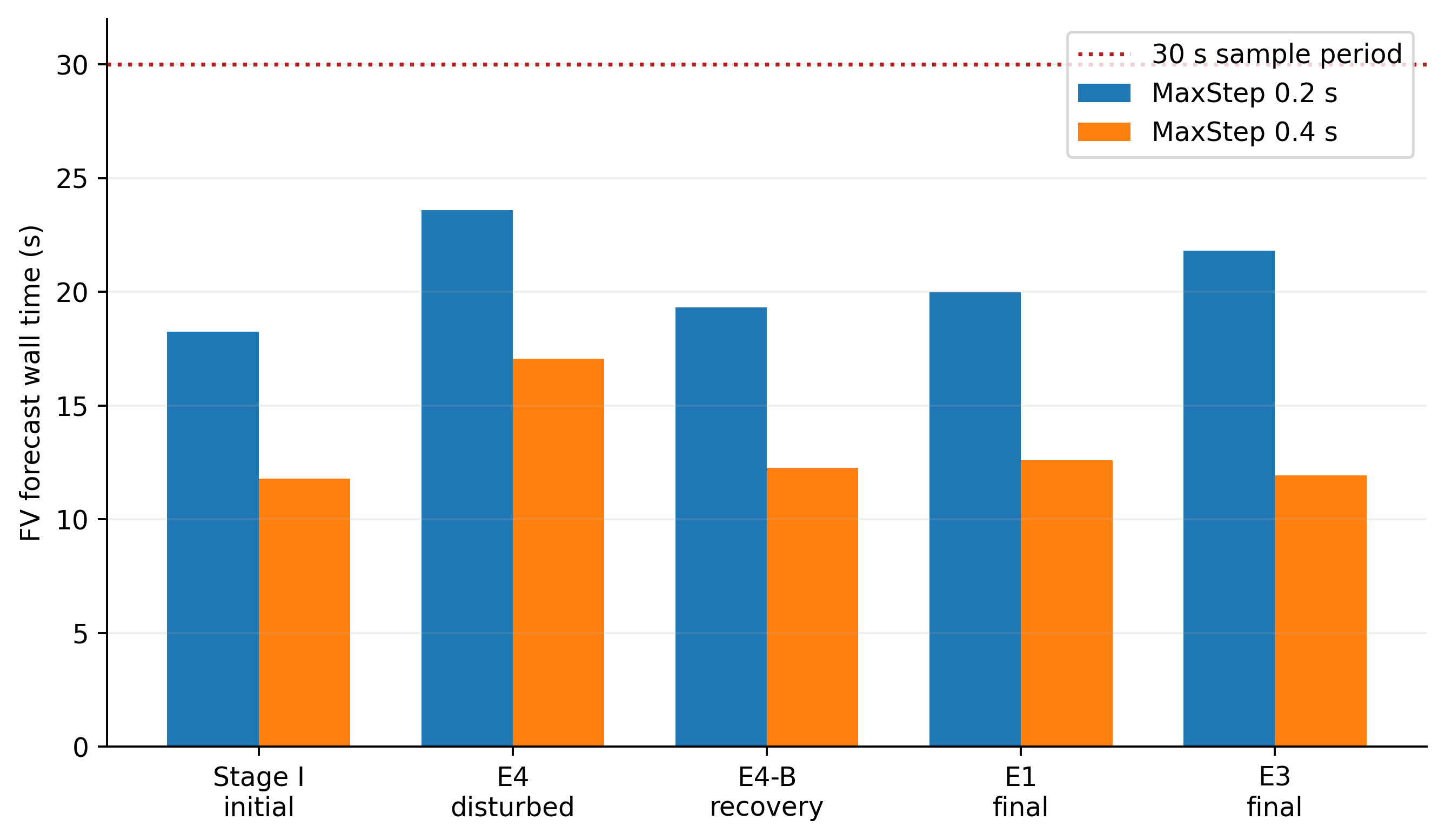}\caption{E7: Measured baseline and accelerated FV forecast times at five saved states (two repeats each). The test excludes full controller overhead and does not reproduce historical worst-case E1 states.}\end{figure*}

\paragraph{Ideal and simulated kill-mud displacement times.}
Using the flow areas specified in Appendix~\ref{app:geometry}, the nominal geometric volumes of the drillstring, annulus and return line are 41.224, 71.928 and 6.841~m$^3$, respectively. At a nominal pump mass flow of 20~kg/s and kill-mud reference density of 1250~kg/m$^3$, the reference volumetric rate is 0.016~m$^3$/s. Ideal sequential displacement times are approximately 42.94, 74.92 and 7.13~min, giving a total of 124.99~min. The completed MPC Stage II instead lasts $16290-6510=9780$~s (163~min), approximately 30.4\% longer. The ideal calculation assumes sharp displacement at constant reference volumetric rate, whereas the simulation requires a kill-mud liquid-mass fraction of at least 0.99 in every domain. Compressibility, numerical interface spreading and pump-flow variation may also contribute to the difference; their individual effects have not been isolated. This comparison is an engineering scale estimate, not a numerical error measurement or field validation. Sun \cite[Sec.~5.4.3]{SunMultiphase} similarly distinguishes bit-arrival, annular displacement and total killing times in a wait-and-weight case study; those case-specific durations are not benchmarks for the present geometry or procedure.

\subsection{Pressure prediction accuracy and computational performance}
The preceding section examined whether the computational time required for hydraulic prediction could be reduced. Here, the accuracy of the pressure predictions is examined throughout both circulations. At each control update, the predicted drillpipe and bottomhole pressures at the end of the first 30~s prediction interval are compared with the corresponding pressures subsequently obtained from the finite-volume simulation.

The supervisor initiated the second circulation at $t=6510$~s, and the complete circulation ended at $t=16{,}290$~s after 543 control updates. At the end of the second circulation, kill mud accounted for approximately 100\%, 99.96\% and 99.02\% of the liquid mass in the drillstring, annulus and choke line, respectively. The prescribed termination criterion of at least 99\% kill mud in each hydraulic domain was therefore satisfied. All recorded QP calls succeeded.

The recorded time, pressure, reference and control trajectories are identical to those of the nominal E1 experiment. Including the initial pressure sample (544 samples), the DPP and BHP reference-tracking RMSE values are 341.0 and 76.0~kPa, respectively. Excluding the initial sample gives 341.3 and 76.0~kPa, consistent with E1. The computational times were recorded separately: eight hydraulic forecasts exceeded the 30~s control interval in this assessment, compared with ten in E1.

\begin{table*}[t]\centering\small
\caption{Pressure prediction errors and computational times over the complete two-stage circulation. Prediction errors compare forecasts with the simulated FV plant, not field measurements.}\label{tab:completed_assessment}
\begin{tabular}{@{}p{.64\linewidth}r@{}}\toprule
Metric & Value\\\midrule
MPC 30~s DPP forecast RMSE & 0.330~kPa\\
MPC 30~s BHP forecast RMSE & 0.394~kPa\\
Constant-command FV 30~s DPP forecast RMSE & 3.684~kPa\\
Constant-command FV 30~s BHP forecast RMSE & 3.662~kPa\\
Maximum absolute MPC DPP/BHP forecast errors & 1.700/1.864~kPa\\
Mean/maximum QP solve time & 0.0038/0.4352~s\\
Mean/maximum nominal FV forecast time & 21.6052/55.7387~s\\
\bottomrule\end{tabular}
\end{table*}

\begin{figure*}[t]\centering
\includegraphics[width=.78\linewidth,height=.32\textheight,keepaspectratio]{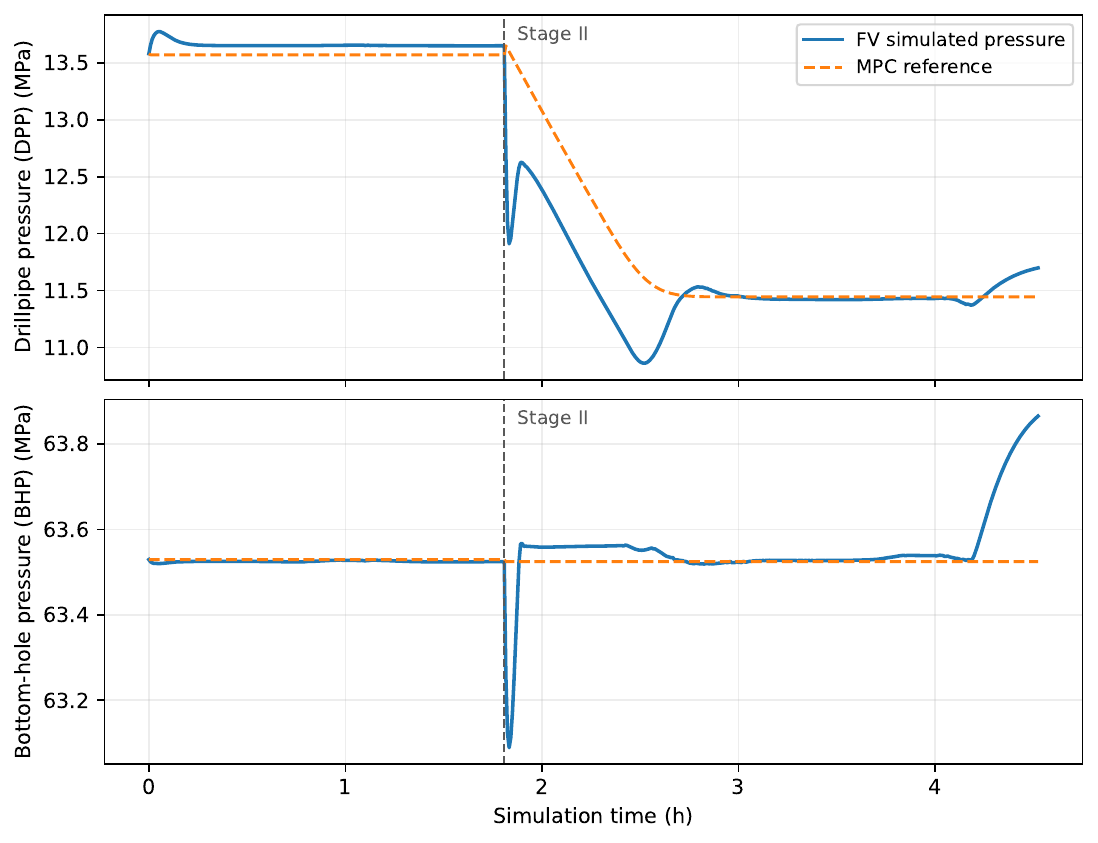}
\caption{Completed two-stage MPC circulation: simulated DPP and BHP versus pressure references. The vertical line marks the Stage II transition. The archived trajectory matches E1; the timing assessment is recorded separately.}\label{fig:completed9}\end{figure*}

\begin{figure*}[t]\centering
\includegraphics[width=.78\linewidth,height=.32\textheight,keepaspectratio]{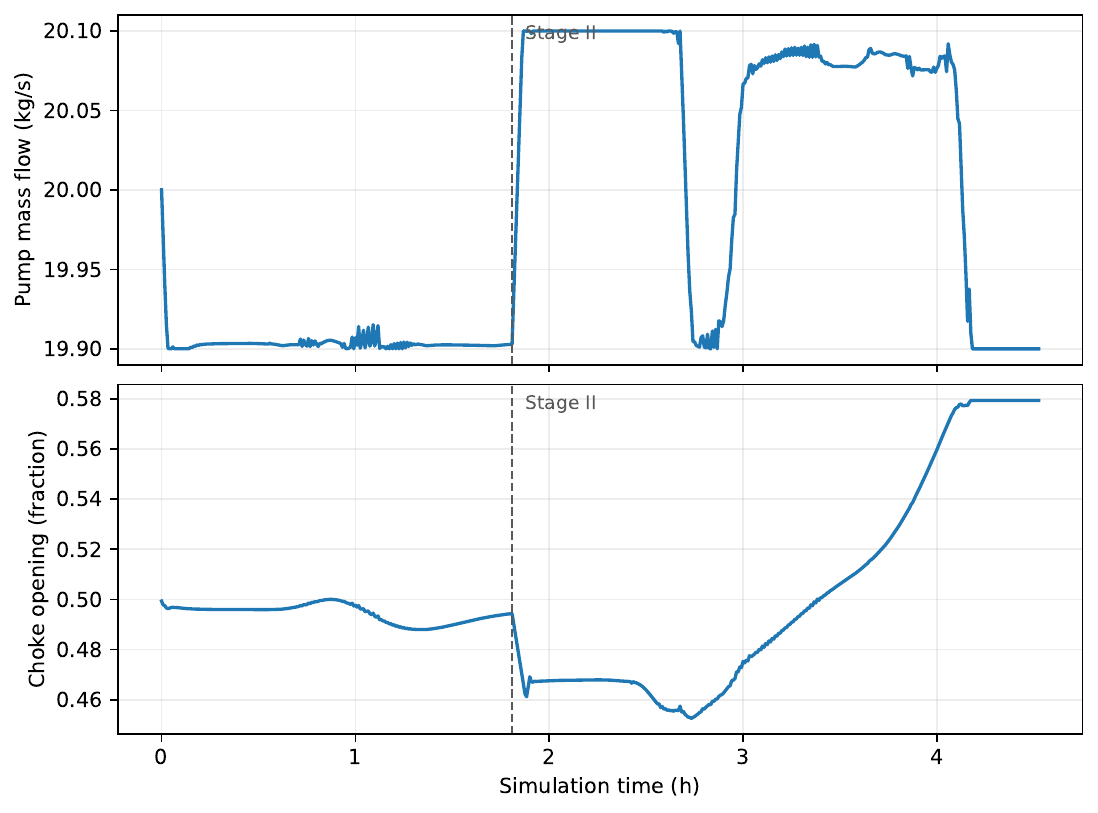}
\caption{Pump mass-flow command and normalized choke opening recorded in the completed two-stage MPC simulation.}\label{fig:completed10}\end{figure*}

\begin{figure*}[t]\centering
\includegraphics[width=.78\linewidth,height=.33\textheight,keepaspectratio]{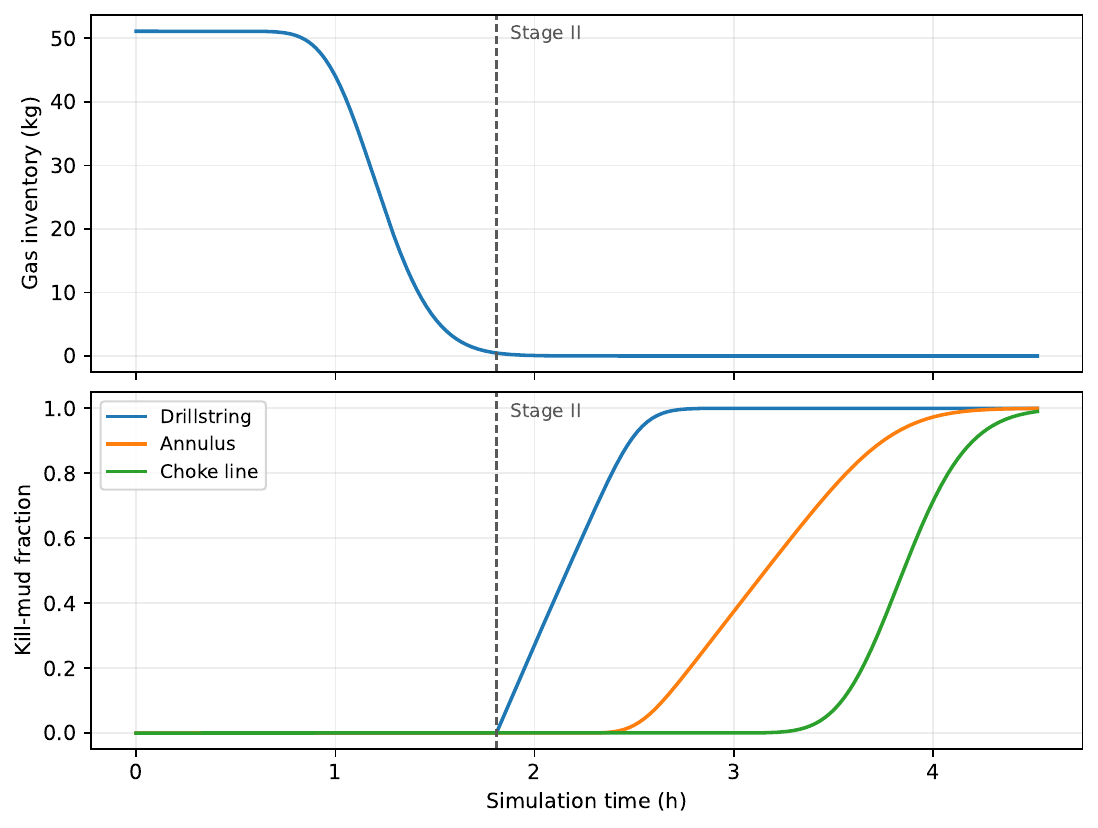}
\caption{Simulated remaining gas inventory and kill-mud fractions in the drillstring, annulus, and choke line during the completed run.}\label{fig:completed11}\end{figure*}

\begin{figure*}[t]\centering
\includegraphics[width=.78\linewidth,height=.33\textheight,keepaspectratio]{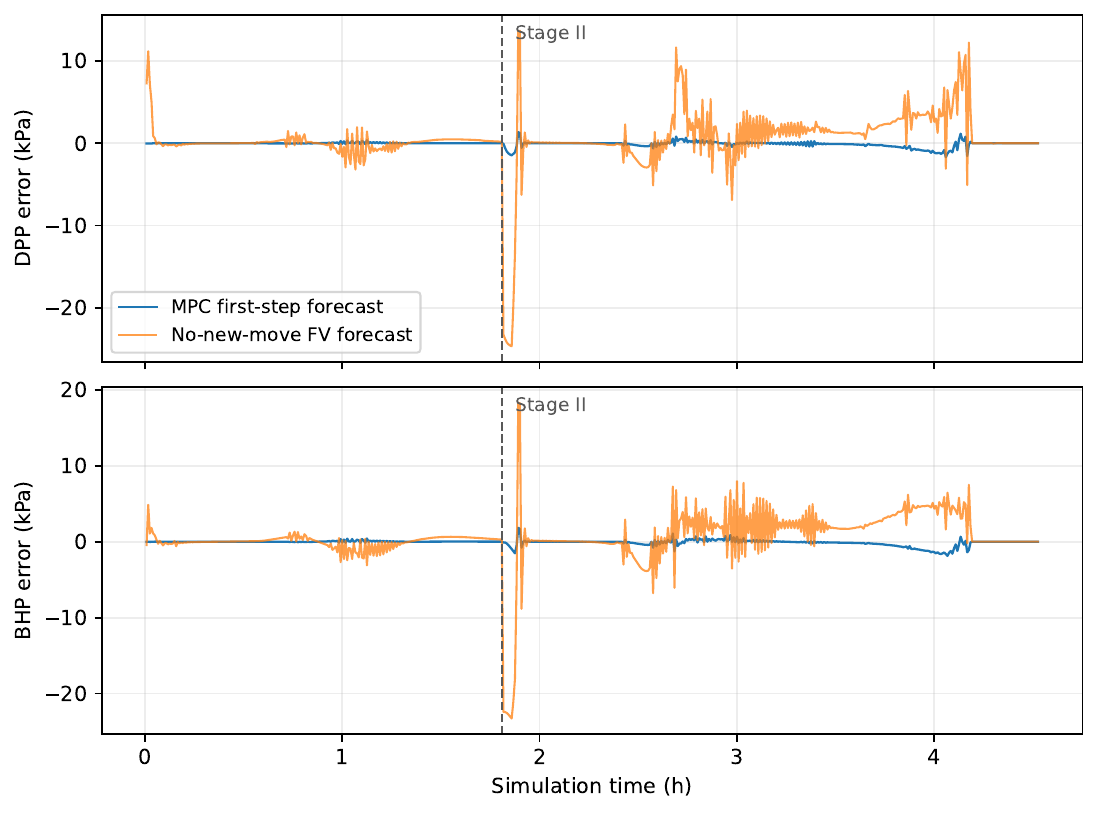}
\caption{First-step (30 s) pressure forecast errors relative to the subsequent FV simulation output. The constant-command forecast assumes no new control move; neither curve is compared with field measurements.}\label{fig:completed12}\end{figure*}

Figures~\ref{fig:completed9}--\ref{fig:completed12} show the circulation trajectories and forecast errors. The short-interval agreement is encouraging, but it does not establish accuracy over the full 300~s MPC horizon. The constant-command FV prediction is a no-new-control-action comparison, not an independent surrogate. The measured nominal FV forecast is substantially more expensive than the QP, and its maximum time exceeds the 30~s sampling period. The timings exclude other tasks such as state estimation, plant integration and response identification; operation within the control interval is therefore not established for the complete algorithm. The completed run imposed actuator constraints but no field-calibrated pore/fracture-pressure envelope. Accordingly, successful QP solution does not establish physical pressure-limit satisfaction. The subsequent investigations therefore distinguish numerical pressure prediction accuracy from the ability of the controller to regulate pressures at different locations in the well.

\begin{table*}[t]\centering\small
\caption{Summary of supplementary numerical investigations and evaluation procedures.}\label{tab:rsequence}
\begin{tabular}{@{}p{.085\linewidth}p{.215\linewidth}p{.35\linewidth}p{.265\linewidth}@{}}\toprule
Test & Objective & Numerical procedure & Evaluation quantities\\\midrule
R01 & Influence of spatial discretization & Compare 93-, 186- and 372-cell models in paired 90~s simulations with original and kill mud under fixed pump and choke commands. & DPP and BHP responses; grid sensitivity.\\[2pt]
R02 & Influence of predicting the DPP reference & Compare constant and predicted DPP references within the MPC horizon over 20 Stage II control updates. & Pressure tracking errors, actuator adjustments and computation time.\\[2pt]
R03-A & Reconstruction of circulation pressures & Repeat the nominal hydraulic simulation using previously recorded MPC commands, without new optimization. & DPP, BHP, subsea annular and surface choke-inlet pressures.\\[2pt]
R03-B & Evaluation of mud displacement & Compare local kill-mud arrival times with ideal volumetric displacement estimates. & Pumping times and local kill-mud mass fractions.\\[2pt]
R03-C & Evaluation of casing-shoe pressure & Reconstruct local annular pressures at five candidate casing-shoe depths during the nominal circulation. & Maximum pressures, corresponding times and equivalent pressure gradients.\\[2pt]
R03-D & Inclusion of a casing-shoe pressure constraint & Extend the MPC pressure prediction and impose an additional upper pressure limit over 40 Stage II control updates. & Predicted and simulated shoe pressures, pressure-limit violations and optimization feasibility.\\[2pt]
R03-E & Evaluation of a pressure margin & Repeat the constrained simulation with a 5~kPa reduction in the pressure limit used by the optimizer. Compare with R03-D and the original MPC. & Pressure-limit violations, DPP and BHP tracking errors and actuator adjustments.\\\bottomrule
\end{tabular}\end{table*}


Following the main numerical experiments, three supplementary investigations examine the influence of spatial discretization, the prediction of the drillpipe pressure reference, and the hydraulic conditions during the two circulations. The third investigation also examines the inclusion of an additional casing-shoe pressure constraint in the MPC formulation. Table~\ref{tab:rsequence} summarizes the objectives, procedures and evaluation quantities for Sections~\mbox{5.7--5.9}.

\subsection{R01: Influence of grid resolution on the Stage II pressure response}
The introduction of heavier kill mud at the beginning of the second circulation changes the hydrostatic pressure distribution and produces a transient hydraulic response. The purpose of this experiment is to examine how the calculated pressure response depends on the spatial discretization of the hydraulic model.

To separate the effect of mud replacement from controller action, two 90~s simulations were performed for each numerical grid. In the first, original mud continued to enter the drillstring; in the second, the inlet fluid was changed to kill mud. The pump and choke commands were identical and remained constant in both simulations. Three grids containing 93, 186 and 372 computational cells were examined.

\begin{figure*}[t]\centering\includegraphics[width=.82\linewidth,height=.45\textheight,keepaspectratio]{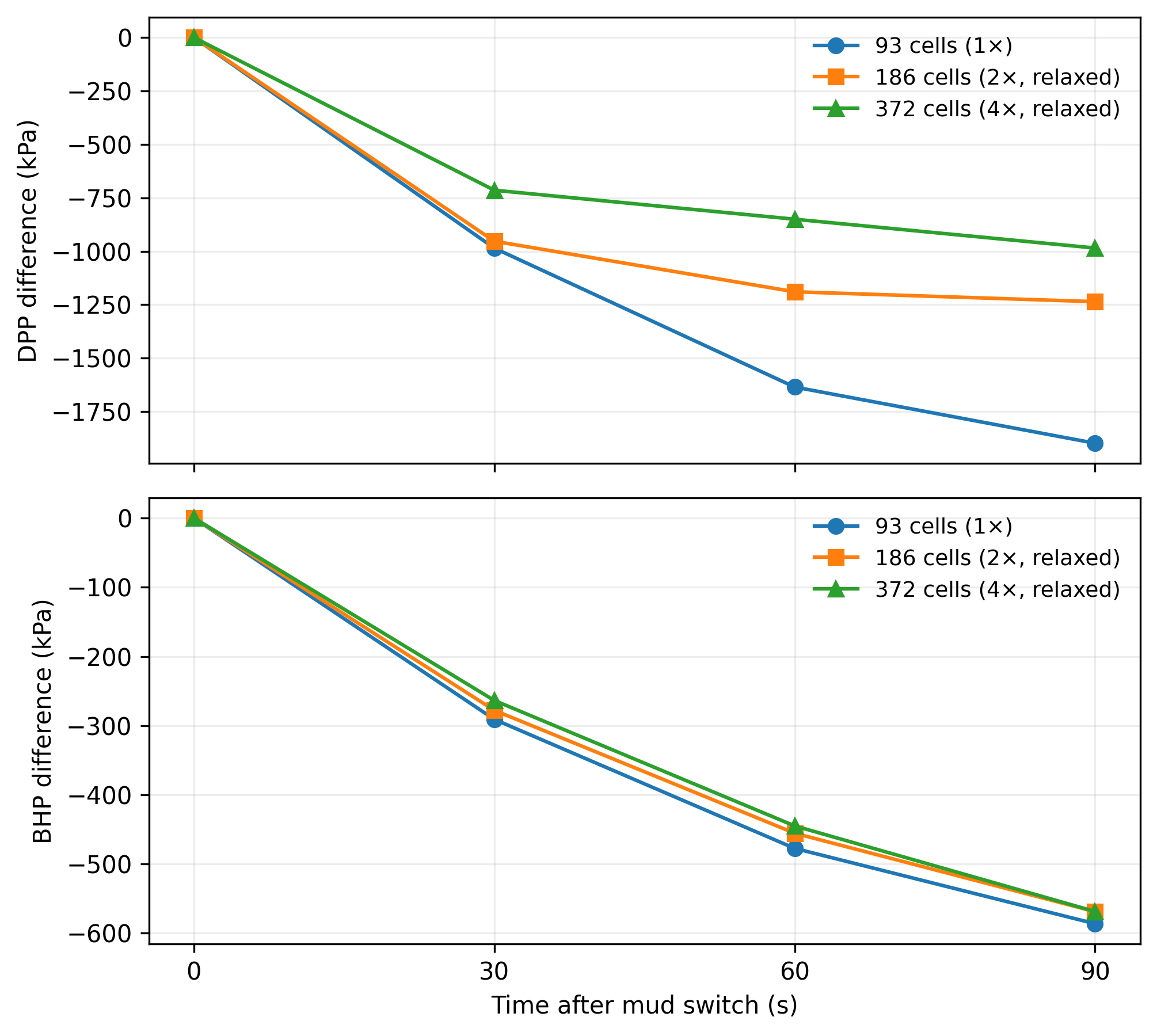}\caption{R01: Paired original-mud and kill-mud pressure differences at three spatial resolutions. Refined initial states are relaxed; their operating points differ.}\label{fig:r01}\end{figure*}

Before the comparisons on the finer grids, the hydraulic model was allowed to approach a more stable operating condition. For the grid containing 372 cells, this procedure reduced the change in DPP under unchanged inlet conditions from $-460.6$ to $+4.3$~kPa over 90~s. However, it also changed the initial pressure distribution. Relative to the original Stage II transition state, the initial DPP decreased by 460.6~kPa and the BHP increased by 456.0~kPa. Since the initial operating conditions were not identical across all three grids, the results assess the influence of grid resolution rather than establish rigorous grid convergence.
\begin{table}[ht]\centering\small
\caption{R01: Pressure differences between the kill-mud and original-mud simulations at 90~s (kPa). The original-mud DPP change is also reported.}\label{tab:r01}
\begin{tabular}{@{}rrrr@{}}\toprule
Cells & Original-mud DPP change & DPP & BHP\\\midrule
93 & 1.6 & $-1898.0$ & $-586.3$\\
186 & 3.2 & $-1235.8$ & $-568.8$\\
372 & 4.3 & $-984.8$ & $-568.6$\\\bottomrule\end{tabular}\end{table}
Table~\ref{tab:r01} and Fig.~\ref{fig:r01} show that introducing kill mud produces a pressure reduction relative to the original-mud simulation even when the pump and choke commands remain unchanged. At the end of the 90~s interval, the difference between the BHP responses obtained with the two finer grids is only 0.242~kPa, although differences of up to 14.2~kPa occur at earlier times.

The calculated DPP response is more strongly affected by grid resolution. Increasing the number of cells from 186 to 372 reduces the magnitude of the final DPP difference by approximately 20.3\%. The calculated velocity in the uppermost drillstring cell also reverses direction, despite the prescribed downward mass flow at the inlet boundary. This behavior depends on grid resolution, and its physical origin has not been established. Furthermore, the centers of the uppermost cells are located at different distances from the inlet boundary on the three grids.

The difference in total fluid mass stored in the well between the original-mud and kill-mud simulations does not, by itself, indicate a numerical mass conservation error. Such an assessment would require accounting for the mass entering and leaving the hydraulic system throughout the simulation.

These results indicate that the predicted pressure response, particularly the drillpipe pressure, remains dependent on spatial discretization. The magnitude of the pressure reduction calculated using the original grid should therefore not be regarded as a quantitatively validated physical prediction.

\subsection{R02: Effect of predicting the Stage II drillpipe pressure reference}
During the second circulation, the hydrostatic pressure contribution inside the drillstring increases as heavier kill mud replaces the original mud. Consequently, a lower surface drillpipe pressure is generally required to maintain the desired bottomhole pressure.

In the original MPC formulation, the DPP reference is recalculated at each control update, every 30~s, and remains constant within the corresponding 300~s prediction horizon. An alternative formulation is examined here, in which the predicted changes in mud composition are used to calculate the future DPP reference over the prediction horizon. Both formulations predict the future hydraulic pressure response. The difference is that the second formulation also predicts the variation of the DPP reference.

For the formulation with a predicted reference, the DPP reference at future step $j$ is
\begin{equation}
p_{\DPP,\mathrm{ref},k+j|k}=p_{\DPP,\mathrm{tr}}-\Delta p_h\hat f_{D,m,k+j|k},
\end{equation}
where $\hat f_{D,m,k+j|k}$ is the predicted drillstring kill-mud liquid mass fraction obtained from the nominal hydraulic forecast under the current commands. The BHP reference remains constant. No future pressure measurements or additional FV integrations are required. The reference values are calculated before solving the optimization problem and remain independent of its decision variables. The optimization problem therefore retains its quadratic structure.

The comparison covers the first 600~s of the second circulation, from 6510 to 7110~s, and includes 20 control updates. Both formulations use the same initial hydraulic state, original 93-cell grid, optimization weights and constraints. The repeated simulation using the original reference formulation reproduces the previously recorded pressures and control commands to the reported numerical precision.

\begin{figure*}[t]\centering\includegraphics[width=.82\linewidth,height=.40\textheight,keepaspectratio]{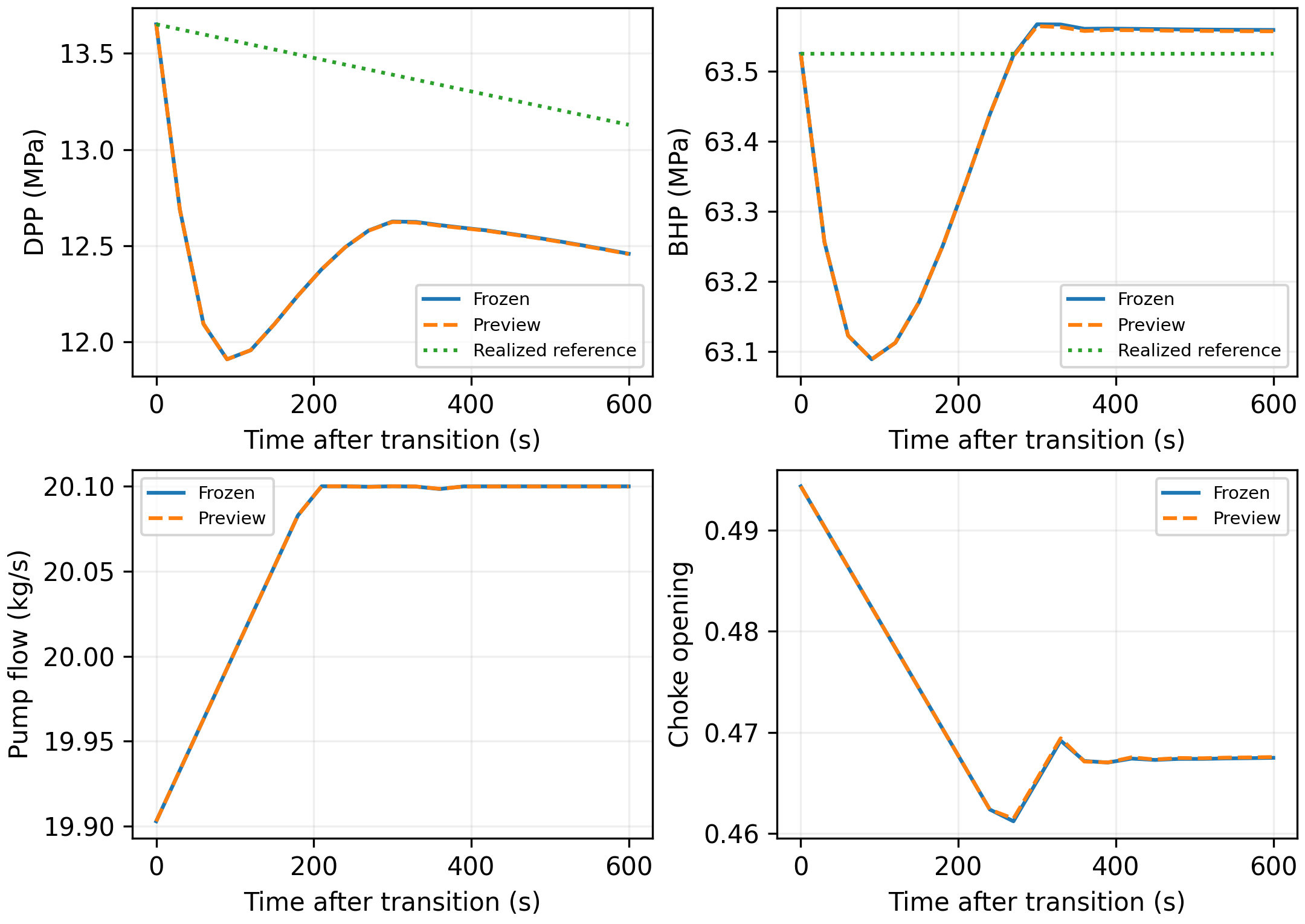}\caption{R02: Constant and predicted DPP references: pressure and actuator trajectories over the first 600 s of Stage II. The curves nearly overlap.}\label{fig:r02}\end{figure*}

For both formulations, the tracking errors are calculated using the reference corresponding to the simulated mud composition at the end of each control interval. This ensures that both controllers are evaluated against the same reference law. The predicted change in the DPP reference at the end of the prediction horizon ranges from approximately $-261$ to $-258$~kPa. Despite this substantial predicted variation, Table~\ref{tab:r02} shows negligible differences in pressure tracking.
\begin{table}[ht]\centering\small
\caption{R02: Comparison of constant and predicted DPP references during the first 600~s of Stage II.}\label{tab:r02}
\begin{tabular}{@{}lrr@{}}\toprule
Metric & Constant & Predicted\\\midrule
DPP RMSE (kPa) & 1006.8 & 1007.7\\
BHP RMSE (kPa) & 206.0 & 205.8\\
Max. DPP error (kPa) & 1662.0 & 1662.0\\
Max. BHP error (kPa) & 435.6 & 435.6\\
Successful QPs & 20/20 & 20/20\\
Median QP time (ms) & 2.31 & 2.37\\
Mean FV time (s) & 20.75 & 23.21\\\bottomrule\end{tabular}\end{table}
The two controllers produce nearly identical pump and choke commands (Fig.~\ref{fig:r02}). During the first six control updates, both controllers increase the pump mass flow and decrease the choke opening at approximately their maximum permitted rates. The pump subsequently operates near its upper limit. Predicting the future pressure reference does not alter these actuator restrictions.

The maximum differences between the two simulations are 0.000142~kg/s in the pump command, 0.000264 in choke opening, and 3.483 and 3.735~kPa in DPP and BHP, respectively. These small differences, together with the observed operation near the actuator limits, suggest that restrictions on actuator adjustments are an important reason for the negligible improvement in pressure tracking. However, the experiment does not establish that these restrictions are the only contributing factor.

Both formulations require one nominal hydraulic prediction per control update, and the recorded optimization times are similar. The difference in measured hydraulic computation times cannot therefore be attributed directly to the calculation of the future reference.

The original formulation, with a constant reference over each prediction horizon, is retained for the principal circulation experiments. This conclusion applies to the operating conditions and actuator limits examined here and does not imply that predicting future reference changes is generally ineffective.

\subsection{R03: Circulation pressures, mud displacement and casing-shoe pressure regulation}
\label{sec:r03}
\paragraph{Reconstruction of the pressure and mud displacement histories.}
The original nominal MPC simulation recorded the pump and choke commands and the corresponding drillpipe and bottomhole pressures throughout both circulations. To examine additional hydraulic quantities, the simulation was repeated using the recorded commands, initial hydraulic conditions, stage transition time and integration settings. No new control optimization was performed. The repeated simulation reproduced the original DPP and BHP at all 544 recorded times, covering 543 control intervals, at stored numerical precision. This confirms numerical reproducibility but does not constitute independent validation of the hydraulic model. The reconstructed hydraulic conditions throughout the well allow additional pressures and local mud compositions to be examined.

\begin{figure*}[t]\centering\includegraphics[width=.79\linewidth]{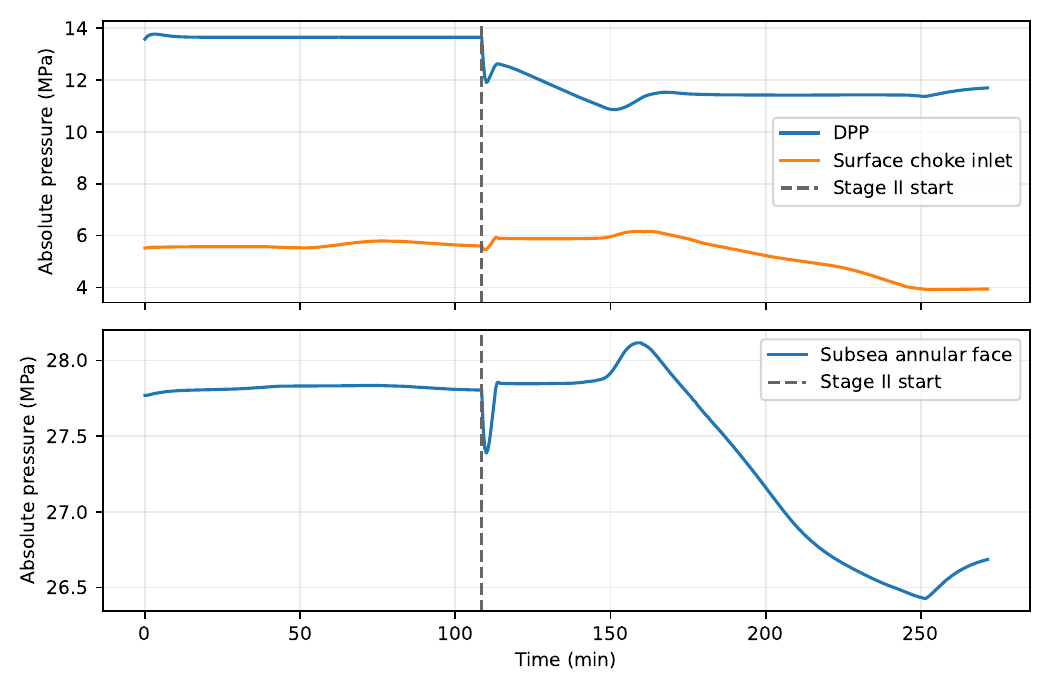}\caption{R03-A: Reconstructed nominal pressure history. The surface choke-inlet pressure and subsea annular face pressure are distinct quantities. The dashed line marks the Stage II transition at 6510~s.}\label{fig:r03pressure}\end{figure*}

Figure~\ref{fig:r03pressure} allows a qualitative comparison with the conventional Driller's Method pressure schedule presented by Sun in Fig.~5.1 \cite[Sec.~5.1.1]{SunMultiphase}. The nearly constant drillpipe pressure during the first circulation and its subsequent reduction as kill mud enters the drillstring are broadly consistent with the conventional schedule.

However, the calculated casing-pressure behavior differs from the conventional schematic. The maximum pressure at the subsea annular boundary is 28.116~MPa absolute at 9540~s, while the maximum pressure upstream of the surface choke is 6.164~MPa absolute at 9510~s. Both maxima occur during the second circulation, whereas the schematic shows a pronounced casing-pressure maximum during the first circulation. The initial pressures are 27.769 and 5.518~MPa, respectively. The difference between the subsea and surface pressures reflects the hydraulic conditions in the return line, including the subsea restriction. The common-velocity assumption for the fluid constituents, initial gas distribution and selected pressure references may contribute to the difference from the conventional schedule, but their individual effects have not been established. Intermediate shutdown and final pressure relief are not simulated. The schematic provides a qualitative description rather than numerical validation data.

\paragraph{Pumping time and mud displacement.}
During the second circulation, kill mud travels down the drillstring, passes through the bit, moves upward through the annulus and reaches the surface through the choke line. The time required to reach each location can be estimated from the cumulative internal volume and the volumetric pumping rate.

The internal volumes of the drillstring, annulus and choke line are approximately 41.22, 71.93 and 6.84~m$^3$, respectively. At a nominal pump mass flow of 20~kg/s and kill-mud reference density of 1250~kg/m$^3$, the reference volumetric flow rate $Q_K$ is 0.016~m$^3$/s. The cumulative ideal displacement time to location $j$ is $\sum_{i\leq j}A_iL_i/Q_K$, where $i$ and $j$ index successive hydraulic domains along the circulation path. This estimate assumes incompressible flow, constant volumetric flow and displacement without mixing. In the simulation, the fluid is compressible, the pump flow varies and the transition between mud compositions occurs gradually.

\begin{figure*}[t]\centering\includegraphics[width=.79\linewidth]{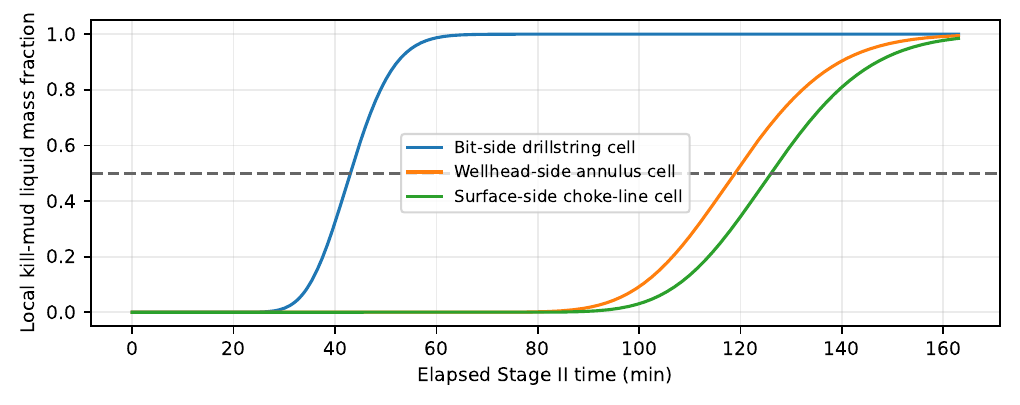}\caption{R03-B: Local kill-mud liquid mass fractions in the terminal cells of the three domains, measured from the start of Stage II. The 50\% crossing is used to estimate kill-mud arrival.}\label{fig:r03transport}\end{figure*}

Table~\ref{tab:r03arrival} and Fig.~\ref{fig:r03transport} show the first sampled times at which the local kill-mud liquid mass fraction reaches 1\%, 50\%, 90\% and 99\% in the terminal cells. Using the 50\% fraction to estimate kill-mud arrival, the calculated times differ from the ideal displacement times by approximately 1--1.3\%. This agreement does not establish accurate transport of a sharp interface. The long intervals between the 1\% and 99\% crossings reflect spreading of the transition between mud compositions, including numerical diffusion. At termination, 163~min after the stage transition, the local fraction in the uppermost choke-line cell is 98.48\%, although the domain-average termination criterion is satisfied. Thus, satisfying the circulation termination criterion does not mean that the kill-mud fraction reaches 99\% at every location in the well.
\begin{table}[htbp]\centering\caption{R03-B: Cumulative displacement times (min from Stage II start). Local values refer to terminal cells, not exact boundary-front arrival.}\label{tab:r03arrival}\small
\begin{tabular}{@{}lrrr@{}}\toprule
Criterion & Bit & Wellhead & Surface\\\midrule
Ideal volume/rate &42.94&117.87&124.99\\
1\% &29.5&87.5&94.5\\
50\% &43.5&119.0&126.5\\
90\% &52.5&140.0&147.0\\
99\% &61.0&159.0&--\\\bottomrule
\end{tabular}\end{table}

\paragraph{Evaluation of casing-shoe pressure.}
Maintaining the desired bottomhole pressure does not necessarily ensure that pressure remains below the allowable limit at every location in the well. Excessive pressure at a casing shoe may fracture the exposed formation. Sun's Eq.~(5.1.12) expresses maximum allowable shut-in casing pressure as $P_a=(G_f-G_m)H_f$, with fracture gradient $G_f$, original-mud pressure gradient $G_m$ and shoe depth $H_f$. This static relationship cannot be applied directly as a dynamic surface-choke pressure limit in the present offshore geometry. Instead, the local absolute annular pressure $p_s$ is evaluated at candidate shoe locations by linear interpolation between neighboring cell-centre pressures. For a common sea-surface reference pressure $p_{\rm ref}$ and total vertical depth $H_f$, the equivalent gradient required to accommodate the recorded peak is
\begin{equation}
 G_{\rm req}=\frac{\max_k p_s(k)-p_{\rm ref}}{H_f}.
\end{equation}
The calculated gradient is a pressure requirement, not an estimate of the actual formation fracture gradient. Establishing an allowable pressure limit for a real deepwater well would require independently determined formation properties, casing geometry and fracture-test data, with a consistent offshore pressure datum including the water column. No casing design or fracture test is available for this numerical well.
\begin{table*}[t]\centering\caption{R03-C: Candidate shoe locations and reconstructed absolute pressure extrema over the complete nominal replay. Equivalent gradients are requirements, not measured fracture gradients.}\label{tab:r03shoe}\small
\begin{tabular}{rrrrrr}\toprule
Below seabed (m)&TVD (m)&Initial (MPa)&Peak (MPa)&Peak time (s)&$G_{\rm req}$ (kPa/m)\\\midrule
500&2000&33.778&34.124&9540&17.012\\
1000&2500&39.804&40.148&9540&16.019\\
1500&3000&45.848&46.199&9600&15.366\\
2000&3500&51.908&52.413&9780&14.947\\
2500&4000&57.740&58.707&9450&14.652\\\bottomrule
\end{tabular}\end{table*}

All candidate pressure maxima in Table~\ref{tab:r03shoe} occur during Stage II. For the subsequent numerical comparison, a location 1500~m below the seabed, corresponding to 3000~m total vertical depth, is selected. An illustrative upper pressure limit of $p_{s,\max}=46.023122$~MPa absolute is defined as the midpoint between the initial and maximum nominal sampled pressures at this location. The original simulation exceeds this limit at 49 of 544 recorded times, with a maximum exceedance of 175.596~kPa. The selected location and limit provide a reproducible numerical test, not a field-established casing design or operating limit.

\paragraph{Inclusion of the casing-shoe pressure constraint.}
The original MPC regulates the drillpipe and bottomhole pressures. To limit pressure at the selected casing shoe, a third predicted pressure is introduced into the optimization problem. It is not assigned a tracking reference; instead, its predicted value must remain below a prescribed upper limit. The original tracking objective and weights remain unchanged. The nominal casing-shoe pressure prediction $b_s$ is obtained from the finite-volume model, and the matrix $G_s$ describing the influence of pump and choke adjustments is calculated using the same finite-difference step-response procedure at the Stage II transition as for the original predictor. The original DPP and BHP coefficients are reproduced at stored precision. With pressures expressed in kPa, the prediction and additional constraint are
\begin{align}
 \hat P_s &= b_s+G_s\Delta U_k,\\
 G_s\Delta U_k &\leq (p_{s,\max}-\delta_s)\mathbf{1}-b_s.
 \label{eq:r03shoeconstraint}
\end{align}
Here $\delta_s$ is a nonnegative pressure margin in kPa, $b_s,\hat P_s\in\mathbb R^{10}$, $G_s\in\mathbb R^{10\times6}$, and $\mathbf1$ is a ten-component vector of ones. The decision vector is the same $\Delta U_k$ as in Eq.~\eqref{eq:pred}. The inequality is enforced at the ten prediction instants, without adding a shoe-pressure tracking weight or slack variable. The original 30~s sampling period, 300~s prediction horizon, 90~s control horizon, tracking weights and actuator bounds are retained. At each control update, the hydraulic model uses the current simulated conditions throughout the well to predict future pressures under the current pump and choke commands. The coefficients describing how changes in these commands affect the predicted pressures are calculated at the beginning of the second circulation and remain unchanged throughout the experiment.

\paragraph{Comparison of controllers during a selected Stage II interval.}
Two additional simulations examine the effect of introducing the casing-shoe pressure constraint. Both start from the same hydraulic conditions and control commands as the original nominal simulation at 8790~s, 300~s before the first recorded violation of the assumed pressure limit. The comparison covers 40 control updates through 9990~s, including the original pressure maximum at 9600~s.

In the first simulation the original upper limit is imposed directly ($\delta_s=0$). In the second, the limit used in the optimization is reduced by 5~kPa, to 46.018122~MPa. This margin is selected after examining the first simulation and is not derived from an independently established prediction-error bound. The original nominal trajectory provides the basis for comparison. The investigation concerns a selected interval of Stage II, not three independent complete circulations. If the optimization problem has no solution satisfying all imposed constraints, the calculation is terminated rather than automatically relaxing the shoe-pressure limit. For the two additional simulations, pressure is evaluated at seven equally spaced times per 30~s interval, including both endpoints. For the original simulation, only control-update samples are available for this comparison.

\begin{figure*}[t]\centering\includegraphics[width=.82\linewidth]{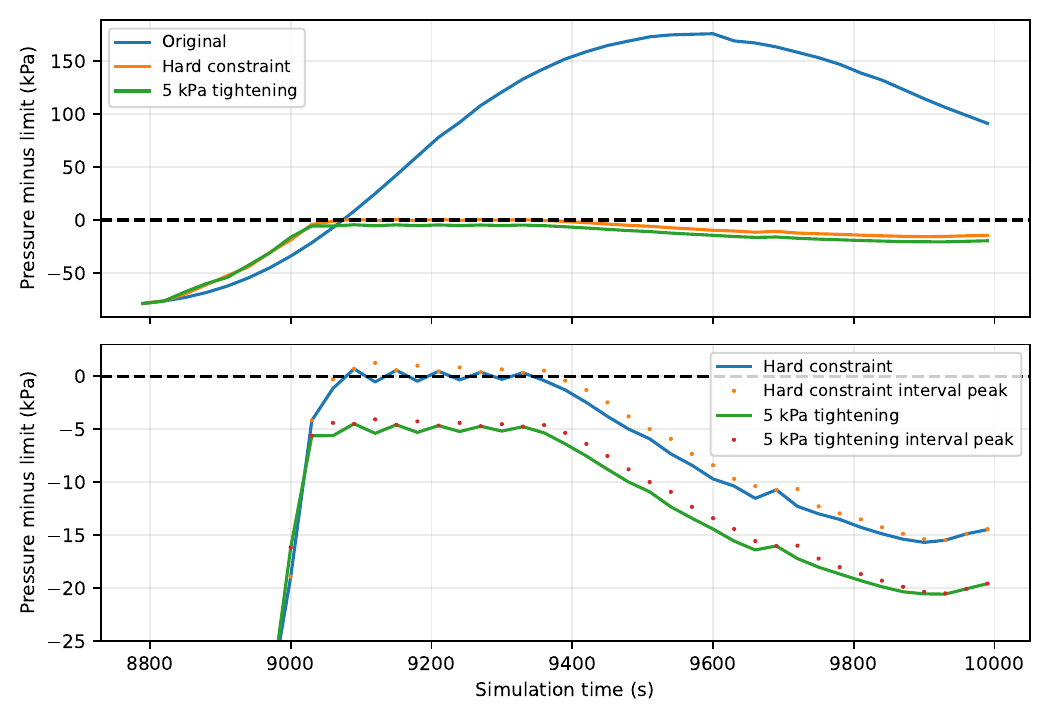}\caption{R03-D/E: Pressure relative to the assumed shoe limit. Top: control-update samples for the original MPC and the controllers with the original limit and the 5 kPa margin. Bottom: expanded view of the two constrained controllers, including sampled interval peaks. The original baseline has no comparable intermediate samples.}\label{fig:r03constraint}\end{figure*}
\begin{table*}[t]\centering\caption{R03-D/E: Comparison over 40 control updates. Tracking RMSE uses the reference schedule of the original simulation for all three trajectories; the new controllers compute their own composition-dependent references online. Interval peaks are sampled, not continuous-time extrema.}\label{tab:r03comparison}\small
\begin{tabular}{@{}lrrr@{}}\toprule
Metric & Original MPC & Original shoe limit & 5 kPa margin\\\midrule
Pressure margin (kPa)&--&0&5\\
Endpoint maximum exceedance (kPa)&175.596&0.701&0\\
Violating endpoints (of 40)&31&5&0\\
Sampled interval maximum exceedance (kPa)&--&1.264&0\\
Intervals with sampled violation (of 40)&--&10&0\\
DPP RMSE (kPa)&503.564&553.658&556.370\\
BHP RMSE (kPa)&20.799&118.882&122.880\\
Successful QPs (of 40)&40&40&40\\
\bottomrule\end{tabular}\end{table*}

Figure~\ref{fig:r03constraint} and Table~\ref{tab:r03comparison} show that introducing the casing-shoe pressure constraint reduces the maximum exceedance at control-update times from 175.596 to 0.701~kPa, a reduction of approximately 99.6\%. Although all quadratic optimization problems are solved successfully, the simulated pressure still exceeds the original limit during ten of the forty control intervals, with a maximum sampled exceedance of 1.264~kPa. Differences between predicted and simulated pressures, together with possible excursions between control updates, can contribute to these violations. Their individual contributions have not been quantified.

Reducing the pressure limit used in the optimization by 5~kPa eliminates all recorded violations during the investigated interval. The maximum sampled casing-shoe pressure is 46.019057~MPa, approximately 4.065~kPa below the original limit. However, improved regulation of casing-shoe pressure is accompanied by larger DPP and BHP tracking errors. Relative to the original MPC, DPP RMSE increases from 503.6 to 556.4~kPa and BHP RMSE from 20.8 to 122.9~kPa. Relative to the controller using the original shoe limit, the margin increases DPP and BHP RMSE by 0.5\% and 3.4\%, respectively. Maximum pump and choke command increments decrease from 0.029986~kg/s and 0.002474 to 0.023688~kg/s and 0.001511, respectively, in this comparison. This does not establish a general reduction in actuator movement.

The results show that limiting pressure at an additional location may require accepting larger tracking errors in the original controlled pressures. The selected 5~kPa margin eliminates recorded violations under the investigated numerical conditions but does not guarantee constraint satisfaction under other operating conditions or between sampled times. The comparison does not establish simultaneous satisfaction of independently validated pore-pressure and fracture-pressure limits.

\section{Discussion}
The numerical experiments demonstrate how the two circulations of Driller's Method can be incorporated into a supervisory model predictive control formulation. The supervisor determines the transition between circulation stages, while the predictive controller coordinates surface pump and choke adjustments to regulate drillpipe and bottomhole pressures.

In the nominal comparison, MPC reduces the DPP and BHP tracking RMSE by approximately 35.8\% and 74.7\%, respectively, relative to the tested PI controller. These results illustrate the performance of the implemented predictive pump--choke coordination under the investigated operating conditions. The PI gains were selected through limited calibration. A comparison with more extensively tuned or stage-dependent PI controllers under the same operating and actuator constraints would provide further information on the relative performance of the two approaches.

At the end of the nominal circulation, the pump mass flow command and choke opening command are approximately 19.900~kg/s and 0.5793, respectively, close to their lower and upper limits. The remaining DPP and BHP tracking errors are +254.9 and +340.4~kPa. The limited scope for further actuator adjustments is consistent with these residual errors, although it does not establish the physical cause of the late-stage pressure increase.

Pressure and actuator constraints are established elements of predictive drilling control \cite{NygaardNaevdal2006}. Breyholtz et al.\ \cite{Breyholtz2011} investigated multivariable predictive drilling control with soft output constraints, while Al Amin et al.\ \cite{AlAminImtiaz2019} demonstrated mode-switching predictive control for kick mitigation. The present study examines these control principles within the specific operating sequence of Driller's Method.

The reduced choke-effectiveness experiment illustrates the relationship between actuator restrictions and pressure regulation. When the available pump and choke adjustments are insufficient to satisfy the prescribed predicted pressure limits, the optimization problem may have no solution satisfying all constraints. Relaxing the pressure constraints allows further adjustments to be calculated, but the simulated pressures may still exceed the original limits. The distinction between obtaining an optimization solution and satisfying physical pressure limits is important in predictive well control.

The grid-resolution investigation shows that introducing heavier kill mud produces a pressure transient even when pump and choke commands remain unchanged. The magnitude of the calculated drillpipe pressure response depends considerably on spatial discretization, whereas the bottomhole pressure response at the end of the investigated interval is less sensitive to grid refinement. These results emphasize the importance of examining numerical accuracy during mud replacement.

Predicting the future drillpipe pressure reference is a natural extension of the original MPC formulation. However, the numerical comparison shows negligible improvement in pressure tracking during the investigated Stage II interval. Under the tested actuator adjustment limits, additional information about the future reference does not necessarily result in substantially different control commands.

The reconstructed pressure and mud displacement histories provide additional information about the hydraulic processes during both circulations. The calculated local kill-mud arrival times are close to ideal volumetric estimates, while the pressure histories reproduce some, but not all, features of the conventional circulation schedule.

The casing-shoe investigation extends the pressure regulation problem to an additional location within the well. Introducing a constraint on the predicted casing-shoe pressure substantially reduces the calculated pressure exceedance. A further reduction of 5~kPa in the pressure limit used by the controller eliminates recorded violations during the selected simulation interval. The accompanying increase in DPP and BHP tracking errors illustrates competing pressure regulation requirements at different locations within the well.

Finally, the computational results show that solving the quadratic optimization problem requires substantially less time than calculating the hydraulic pressure predictions. The tests with a larger maximum integration step demonstrate that hydraulic prediction time can be reduced at selected operating conditions. Further development of the hydraulic predictor is therefore the principal requirement for reducing overall controller computation time.

\subsection{Limitations}
The hydraulic model employs a common velocity for the fluid constituents and simplified choke flow characteristics. Relative motion between gas and liquid, gas dissolution and transitions between multiphase flow regimes are not explicitly represented. Previous investigations \cite{SunMultiphase,NygaardNaevdal2006,Zhou2018} illustrate the importance of gas transport mechanisms and initial gas distribution in determining pressure evolution. The predicted gas removal duration, casing-pressure history and transition time between circulations are therefore dependent on the adopted hydraulic representation.

Although the model includes a pressure-dependent formation influx mechanism, this mechanism is disabled during the two circulation stages investigated here. The simulations address removal of an existing gas influx and subsequent replacement of the original drilling fluid with kill mud. Continued or renewed formation influx under underbalanced conditions is not investigated.

The grid-resolution results indicate that the calculated pressure transient during introduction of kill mud is not fully independent of spatial discretization. In addition, the different initial operating conditions obtained on the finer grids prevent the comparison from constituting a rigorous grid-convergence study.

The pressure limits used in the numerical experiments are illustrative rather than derived from independently established formation and casing data. The selected casing-shoe location and corresponding pressure limit provide a controlled numerical investigation of the additional pressure constraint. The 5~kPa pressure margin is determined from the results of the investigated simulation and is not based on a general bound on prediction errors. The absence of recorded violations therefore does not establish continuous-time constraint satisfaction or robustness under different operating conditions.

The controller uses the simulated hydraulic state throughout the well and the simulated bottomhole pressure. In an actual installation, hydraulic conditions not directly measured would need to be estimated from available measurements. The measurement-based predictive control architecture investigated by Park et al.\ \cite{ParkPrice2020} provides a relevant example of the importance of state estimation and hydraulic model calibration in managed pressure drilling.

The small 30~s pressure prediction errors reported here are obtained by comparing predictions with the finite-volume simulation. They do not establish prediction accuracy over the complete 300~s horizon or agreement with field measurements. Furthermore, some hydraulic predictions require more time than the prescribed 30~s control interval. The simulations assume synchronous control updates and do not account for the additional delays that would result from these computation-time overruns in an actual implementation.

As discussed by Di Maio et al.\ \cite{DiMaio2022}, delays in kick detection and intervention can influence the progression of well-control incidents. The present investigation begins after the gas influx has occurred and does not address kick detection, operator-response delays or blowout preventer reliability. Consequently, the numerical pressure regulation results cannot be interpreted as a quantitative assessment of blowout risk.

These limitations define the scope of the present study, which concerns the numerical evaluation of supervisory predictive control during the two circulations of Driller's Method.

\subsection{Future work}
Further development of the proposed control formulation requires validation of the hydraulic model using documented well geometry, fluid properties and pressure measurements, or comparison with an independently established well-control simulator. Particular attention should be given to gas--liquid transport, choke flow characteristics and the determination of pressure limits from formation and casing data.

For field applications, the temperature distribution along the wellbore and choke line should also be considered. The variation of temperature with depth, together with heat transfer between the circulating fluids, surrounding formation and seawater, may influence fluid density, viscosity, gas expansion and the resulting pressure losses. Extending the hydraulic model to include energy conservation and temperature-dependent fluid properties would provide a more comprehensive basis for pressure prediction under deepwater operating conditions. The possible formation and decomposition of gas hydrates should also be considered where relevant to the operating conditions \cite[Ch.~7]{SunMultiphase}.

Information obtained from well logging and formation evaluation could support the calibration of the hydraulic model and the identification of formation-related pressure limits. Available surface and downhole measurements could subsequently be used to update the estimated hydraulic state and pressure predictions during circulation. The availability, accuracy and transmission delays of these measurements should be considered when adapting the proposed controller to field operations.

A second direction concerns estimation of hydraulic conditions throughout the well from available measurements. The effects of measurement delays, uncertain gas distribution, disturbances and actuator behavior should be incorporated into the evaluation of the controller. Methods for handling model and measurement uncertainty could then be investigated, particularly when predicted pressures approach their prescribed limits.

The computational results motivate development of faster hydraulic prediction methods. Reduced-order models, surrogate models and more efficient numerical integration procedures should be evaluated against the finite-volume reference model. Their assessment should include pressure prediction accuracy, behavior near pressure limits and performance during closed-loop operation. Since quadratic optimization requires only a small fraction of total computation time, reducing hydraulic prediction time is the principal computational objective.

A broader extension concerns application of supervisory predictive control to continuous deepwater drilling, where well depth and operating conditions change during drilling. This introduces additional hydraulic and operational requirements that differ from those of the fixed-depth circulation problem investigated here. The role of the blowout preventer should be considered within an independent well-safety system rather than as an ordinary actuator for continuous pressure regulation.

Learning-based prediction methods and optimization initialization techniques may also be investigated. Their usefulness should be assessed through comparisons of prediction accuracy, pressure constraint satisfaction and total controller computation time.

\section{Conclusions}
A supervisory model predictive control formulation for the two circulations of Driller's Method has been developed and evaluated using a three-domain multiphase finite-volume hydraulic model. The numerical investigations support the following conclusions:
\begin{enumerate}
\item The supervisory formulation coordinates the transition between the two circulations and the adjustment of the surface pump and choke. In the nominal comparison, DPP and BHP tracking RMSE are reduced by approximately 35.8\% and 74.7\%, respectively, relative to the tested PI controller.
\item A reduction in the effective choke opening can prevent the controller from satisfying the prescribed predicted pressure constraints. Relaxing these constraints allows further control adjustments to be calculated but does not necessarily ensure that simulated pressures remain within the original limits.
\item Introduction of heavier kill mud produces a pressure transient even under constant pump and choke commands. The calculated DPP response depends considerably on spatial discretization, while the terminal BHP response is less sensitive to grid refinement.
\item Predicting the variation of the DPP reference over the prediction horizon produces negligible improvement in pressure tracking during the investigated 600~s Stage II interval. The original formulation, with a constant reference within each prediction horizon, is therefore retained.
\item The reconstructed pressure histories reproduce some, but not all, features of the conventional circulation schedule. Local kill-mud arrival times, estimated using the 50\% liquid mass fraction, differ from ideal volumetric displacement times by approximately 1--1.3\%.
\item Introducing a casing-shoe pressure constraint reduces the maximum recorded pressure exceedance at control-update times by approximately 99.6\%. A further reduction of 5~kPa in the pressure limit used by the controller eliminates recorded violations during the selected 40-update comparison, with an accompanying increase in DPP and BHP tracking errors.
\item The computational assessment identifies hydraulic prediction as the principal computational requirement of the controller. The tests with a larger maximum integration step demonstrate that hydraulic prediction time can be reduced at selected operating conditions. The small pressure prediction errors over the first 30~s of the prediction horizon also support further investigation of computationally efficient hydraulic prediction methods.
\end{enumerate}

The study provides a numerical assessment of supervisory predictive control for the two-stage circulation process. Independent hydraulic validation, measurement-based state estimation, established formation pressure limits and further computational improvements are required before evaluating its suitability for operational well control.

\appendix
\section{Numerical geometry parameters}\label{app:geometry}
The numerical flow areas used in the hydraulic model, reported to eight decimal places, are $A_D=0.00916088$, $A_A=0.02397585$ and $A_C=0.00456037$~m$^2$. These values are consistent with circular drillstring and choke-line passages and a concentric annulus:
\begin{equation}
 A_D=\frac{\pi d_{D,i}^2}{4},\quad
 A_A=\frac{\pi(D_{w,i}^2-d_{D,o}^2)}{4},\quad
 A_C=\frac{\pi d_{C,i}^2}{4}.
\end{equation}
The equivalent dimensions reconstructed from the stored areas and hydraulic diameters are $d_{D,i}=0.108$~m, $D_{w,i}=0.216$~m, $d_{D,o}=0.127$~m and $d_{C,i}=0.0762$~m. Here $D_{w,i}$ denotes the outer boundary diameter of the annular flow passage and $d_{D,o}$ the drillstring external diameter. The annular hydraulic diameter is $D_{w,i}-d_{D,o}=0.089$~m. The additional digits in the reported areas reflect geometric calculation, not measured dimensional accuracy.

\end{document}